\documentclass[fleqn,usenatbib]{mnras}
\usepackage{showyourwork}

\usepackage{mathptmx}
\usepackage[T1]{fontenc}
\usepackage{graphicx}
\usepackage{amsmath}
\usepackage{amssymb}
\usepackage{booktabs}
\usepackage{lastpage}
\makeatletter\newcommand{\intexttable}{\def\@captype{table}\let\@makecaption=\SFB@maketablecaption\fstyle@table}\makeatother

\newcommand{\msun}{\,\mathrm{M}_{\odot}}
\newcommand{\rsun}{\,\mathrm{R}_{\odot}}
\newcommand{\gaia}{Gaia}
\newcommand{\aast}{\mathcal{A}_2}
\newcommand{\teff}{T_{\rm eff}}
\newcommand{\logg}{\log g}
\newcommand{\porb}{P_{\rm orb}}

\title[Wide unseen companions to white dwarfs]{Wide unseen companions to white dwarfs within 500\,pc from joint \gaia{} DR4 and multi-epoch archival astrometry}

\author[S. Scaringi et al.]{Simone Scaringi$^{1,2}$\thanks{E-mail: simone.scaringi@durham.ac.uk},
Paul J. Groot$^{3,4,5}$,
Christian Knigge$^{6}$,
James Munday$^{7}$,
\newauthor
Kieran O'Brien$^{8}$
\\
$^{1}$Centre for Extragalactic Astronomy, Department of Physics, Durham University, South Road, Durham DH1 3LE, UK\\
$^{2}$INAF--Osservatorio Astronomico di Capodimonte, Salita Moiariello 16, I-80131 Naples, Italy\\
$^{3}$Department of Astrophysics/IMAPP, Radboud University, PO Box 9010, 6500 GL Nijmegen, The Netherlands\\
$^{4}$Department of Astronomy, University of Cape Town, Private Bag X3, Rondebosch 7701, South Africa\\
$^{5}$South African Astronomical Observatory, PO Box 9, Observatory 7935, South Africa\\
$^{6}$School of Physics and Astronomy, University of Southampton, Highfield, Southampton SO17 1BJ, UK\\
$^{7}$Institute for Physics and Astronomy, University of Potsdam, Karl-Liebknecht-Str. 24/25, 14476 Potsdam, Germany\\
$^{8}$Centre for Advanced Instrumentation, Department of Physics, Durham University, South Road, Durham DH1 3LE, UK
}

\date{Submitted to MNRAS 2026 December 23}
\pubyear{2026}

\begin{document}
\label{firstpage}
\pagerange{\pageref{firstpage}--\pageref{LastPage}}
\maketitle

\begin{abstract}
White dwarfs (WDs) are well suited to searches for unseen companions because photometry alone can rule out main-sequence companions. \gaia{} Data Release~4 (DR4) provides orbits for such binaries only up to periods of $\approx 6.5\,$yr, just beyond its $5.5\,$yr baseline. Wider companions show up as excess astrometric scatter and curved arcs. In work carried out largely by generative AI agents, we search for such companions to WDs within $500\,$pc that have no DR4 orbit, adding SDSS, Pan-STARRS1 and ZTF positions spanning up to $26\,$yr. Of $48$ isolated WDs with excess astrometric scatter and photometry consistent with a single WD, 28 show orbital motion. For 13 of these, the archival positions pin down the period ($5\text{--}15\,$yr) and show mostly modest eccentricities, none with \gaia{} data alone. The other 15 are open arcs, with lower limits on their periods. Only Gaia\,BH27 requires a companion that is neither a WD nor a neutron star (NS): a black hole (BH) of $8.1^{+1.1}_{-0.9}\msun$, the nearest known at $130\,$pc. The $0.84 \pm 0.04\msun$ WD\,J1203$-$0351 has a companion of $1.35^{+0.27}_{-0.19}\msun$, a NS or a massive WD, and three open arcs could host a NS, BH or WD. Most of the other 23 are probably wide double WDs. These masses assume random orientations and log-uniform priors on companion mass and period. With \gaia{} data alone, a Gaussian prior on the Thiele--Innes elements, which favours large orbits, would raise the lower mass limits of open arcs about sevenfold, making many WD companions appear to require a NS or BH.
\end{abstract}

\begin{keywords}
astrometry -- binaries: general -- stars: black holes -- stars: neutron -- white dwarfs
\end{keywords}

\section{Introduction}
\label{sec:intro}

Compact remnants in detached binaries provide the cleanest dynamical probes of massive-star evolution, common-envelope physics, and supernova natal kicks \citep{Tauris1999,Hobbs2005,Tauris2006,Ivanova2013,Nelemans2025}. In accreting systems, such as X-ray binaries and cataclysmic variables, mass transfer, outburst selection and accretion-disc physics complicate any reconstruction of the binary's history \citep{Warner1995,RemillardMcClintock2006,CasaresJonker2014,Scaringi2026_Unreview}. Detached binaries, in which a luminous star and an unseen brown dwarf, white dwarf (WD), neutron star (NS) or black hole (BH) orbit their common centre of mass, preserve the binary architecture more directly.

\gaia{} astrometry has turned the census of such systems from a handful of serendipitous radial-velocity (RV) discoveries into a systematic Galactic survey \citep{ElBadry2023_BH1,GaiaCollab2024_BH3,ElBadry2024_NS,Shahaf2023,Nelemans2026a}. Data Release~4 (DR4; \citealt{GaiaCollab2026_DR4}) extends the baseline to $5.5\,$yr and, for the first time, provides epoch astrometry: one position measurement for each transit of a star across the focal plane \citep{GaiaCollab2026_DR4,Hernandez2026_DR4,Arenou2026}. This opens the search for unseen companions to much fainter stars. Searches of the DR4 catalogue of two-body orbits (\texttt{nss\_two\_body\_orbit}) have already found dozens of WD+NS candidates and the WD+BH system Gaia\,BH21 \citep{GaiaCollab2026_BH,Nelemans2026b}, alongside larger samples of candidate NS companions to main-sequence stars \citep{Shahaf2026}. A second WD+BH binary, Gaia\,BH27, has been reported from the DR4 epoch astrometry \citep{ElBadry2026_BH27}.

White dwarfs are particularly well suited to such searches. They are so faint and blue that their spectral energy distributions (SEDs) can rule out main-sequence companions, and with them most triple-star impostors. A WD's SED cannot, however, rule out a second WD of similar temperature, whose light would also weaken the astrometric signal \citep{Nelemans2026a}.

The DR4 orbit catalogue nevertheless misses the widest of these binaries. The \gaia{} non-single-star (NSS) processing needs to see nearly a full orbital cycle before it accepts an orbit \citep{Halbwachs2023,Arenou2026}, so the catalogue orbits of WDs with unseen companions stop at periods just beyond the baseline \citep{Nelemans2026b}. Yet WD+NS and WD+BH binaries with periods of a decade or more probe mass transfer, common-envelope evolution and supernova kicks in a regime that the catalogue orbits cannot reach \citep{Tauris1999,Breivik2017_BH,HiraiMandel2022,ElBadry2024_NS,Nelemans2025}. In DR4, such systems appear either as acceleration solutions \citep{Arenou2026} or as single stars whose astrometric fits are poor, with an elevated renormalised unit weight error (\textsc{ruwe}) and coherent curvature in their epoch residuals \citep{ElBadry2026_BH27}. When the \gaia{} data cover only a small part of the orbit, and no RVs are available, the period, eccentricity and companion mass are strongly correlated. Positions measured from the ground years before or after the \gaia{} observations, and tied to the DR4 reference frame using nearby stars, lengthen the baseline and break much of this correlation. \citet{ElBadry2026_BH27} closed the orbit of Gaia\,BH27 in this way, and \citet{ElBadry2026_OpenOrbit} have since searched the DR4 epoch astrometry for orbits more broadly.

In this paper, we search WDs within $500\,$pc that have no DR4 catalogue orbit for such wide unseen compact companions. We fit the \gaia{} DR4 epoch astrometry of each candidate jointly with archival positions from SDSS, Pan-STARRS1 and the Zwicky Transient Facility (ZTF), which together extend the baseline to up to $26\,$yr. To complement the closed-orbit catalogue of \citet{Nelemans2026b} at wider orbits, we adopt their colour--magnitude selection of WDs and test our point-source cuts on their sample. Most of the work was carried out by two generative AI agents under the direction of the lead author, as described in the note on AI use at the end of the paper.

We begin in Section~\ref{sec:principles} by explaining how a companion mass is obtained from astrometry, how much of a wide orbit \gaia{} can detect, and how light from the companion affects the result. Section~\ref{sec:sample} describes the selection of the sample, and Section~\ref{sec:methods} the orbit fits and the measurement of the WD masses. We present the results in Section~\ref{sec:results} and discuss what they imply for the population of wide WD binaries, for other searches based on partial orbits, and for follow-up in Section~\ref{sec:discussion}. Section~\ref{sec:conclusions} summarises our conclusions.

\section{From astrometric wobble to companion mass}
\label{sec:principles}

We first set out the basic logic of the method: how an astrometric orbit yields a companion mass, which wide binaries \gaia{} can detect at all, and how the answer changes if the companion is not completely dark.

\subsection{The orbit of a white dwarf with a dark companion}
\label{sec:basics}

Consider a WD of mass $M_1$ with a companion of mass $M_2$ that emits no light, on an orbit of period $\porb$ at a distance $d$. Both stars orbit their common centre of mass, and \gaia{} sees the WD trace out a small ellipse on the sky. Its angular semi-major axis, $a_0$, follows from Kepler's third law and the fraction $M_2/(M_1+M_2)$ of the separation that belongs to the WD. In convenient units, $a_0 = \aast\,(\porb/\mathrm{yr})^{2/3} / d$, with $a_0$ in mas, $d$ in kpc and
\begin{equation}
\aast \equiv \frac{M_2}{(M_1 + M_2)^{2/3}}
\label{eq:a2}
\end{equation}
in units of $\msun^{1/3}$. This astrometric mass function \citep[][following \citealt{Shahaf2019}]{Nelemans2026a} is what an astrometric orbit actually measures, once its period and the distance are known. It depends only weakly on the mass of the luminous star, but turning it into a companion mass still requires $M_1$.

For a WD, $M_1$ can be measured from photometry alone, using what is often called the photometric technique \citep{Bergeron2001,GentileFusillo2019,Bergeron2019}. The shape of the SED fixes the effective temperature, $\teff$. Given $\teff$, the observed absolute flux fixes the angular size of the star, $R_1/d$, and the parallax converts this into a radius, $R_1$. Since a more massive WD has a predictably smaller radius, the mass--radius relation of WD cooling models then gives $M_1$. The method relies mainly on the radius rather than on detailed line profiles, so low-resolution spectra and broad-band photometry are sufficient. The spectral type still matters, because it sets which model atmospheres and which mass--radius relation are used (Section~\ref{sec:atm}). With good parallaxes it gives masses to a few hundredths of a solar mass (Section~\ref{sec:atm}). In any case, equation~(\ref{eq:a2}) shows that $M_2$ depends on $M_1$ only weakly, through the total mass.

\subsection{What \gaia{} can see of a wide orbit}
\label{sec:sensitivity}

\gaia{}'s standard astrometric solution treats every star as single and describes its motion with five parameters: its position, its proper motion in two coordinates and its parallax. If the orbital period is much longer than the $5.5\,$yr DR4 baseline, the WD covers only a short arc of its orbit during the mission. A straight line traversed at constant speed then matches this arc's average position and average velocity, so the five-parameter solution absorbs most of the orbital motion. Only the curvature of the arc is left over in the residuals. Relative to $a_0$, this curvature signal falls as $\porb^{-2}$ (Appendix~\ref{app:sensitivity}). Since $a_0$ itself grows only as $\porb^{2/3}$, a companion of given mass leaves the largest residuals when its period is comparable to the baseline, near $\porb \approx 5\,$yr, and progressively smaller ones at longer periods.

\begin{figure*}
\centering
\includegraphics[width=0.98\textwidth]{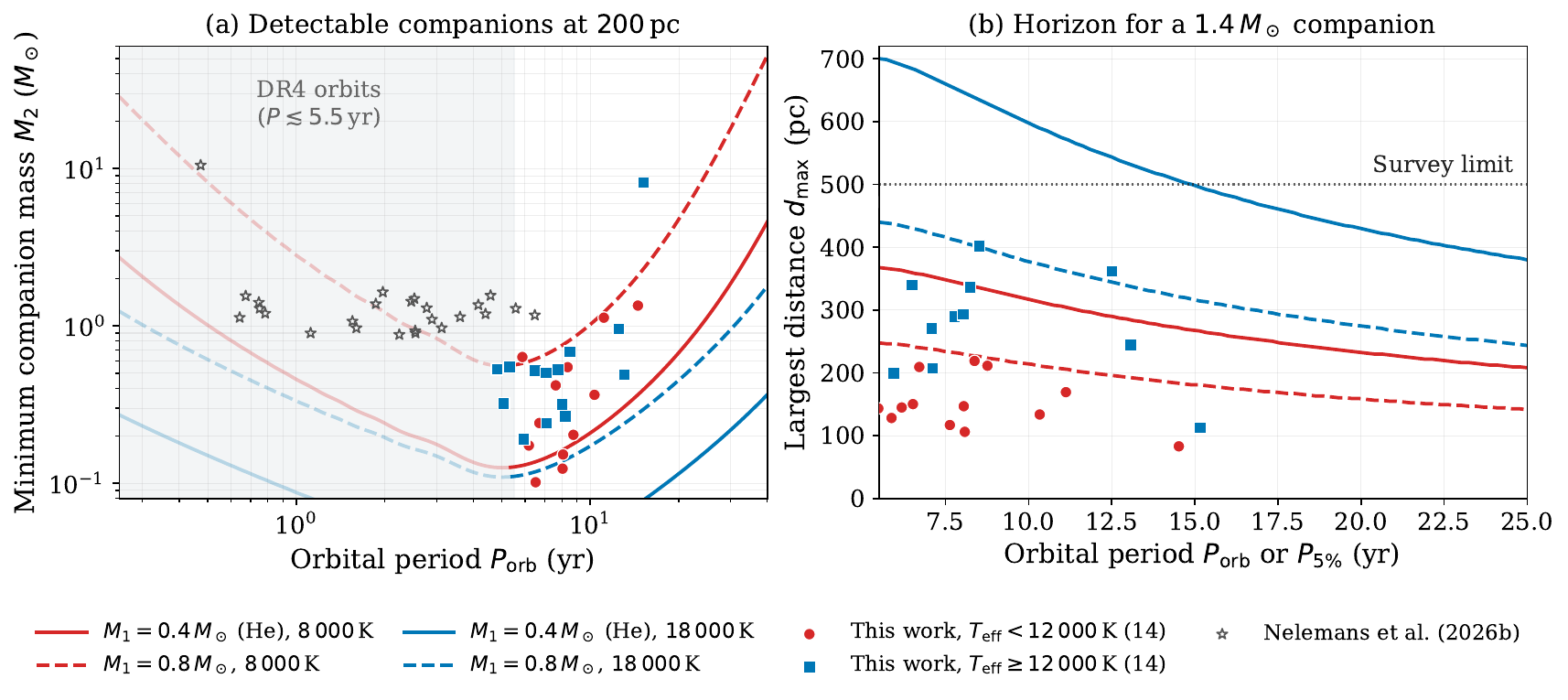}
\script{fig2_sensitivity_500pc.py}
\caption{Sensitivity of the selection ($\textsc{ruwe} > 1.25$) for WDs of $0.4\msun$ (solid) and $0.8\msun$ (dashed) at $8\,000\,$K (red) and $18\,000\,$K (blue), with absolute magnitudes from the cooling tracks of \citet{Bedard2020}, for a helium core at $0.4\msun$ (Section~\ref{sec:sensitivity}). \textit{(a)} Smallest detectable companion mass against orbital period at $200\,$pc. The curves are faded below $5.5\,$yr, where DR4 orbital solutions take over. The 28 WDs with orbital motion found in this paper (circles and squares, at their median $M_2$ or its $5\,$per cent lower limit, and at their own distances) lie just beyond that boundary. The closed-orbit systems of \citet{Nelemans2026b} (stars) are shown for context only. They come from DR4 orbital solutions, which reach periods of $\approx 6.5\,$yr, slightly beyond the baseline, and lie above $\aast = 0.7$, the boundary those authors adopt between WD+WD and WD+NS candidates. Lighter companions at periods below $5.5\,$yr are therefore missing from both samples: ours excludes sources with DR4 orbits, and theirs keeps only $\aast \geq 0.7$. \textit{(b)} Largest distance at which a $1.4\msun$ companion is detectable, with the 28 WDs plotted at their five-parameter distances $d_{\rm 5p}$. Low-mass, hot WDs are seen farthest.}
\label{fig:sens}
\end{figure*}

\gaia{} summarises the residuals of the single-star solution in the \textsc{ruwe}, which is close to unity for a well-behaved single star. Our selection (Section~\ref{sec:sample}) requires $\textsc{ruwe} > 1.25$. Fig.~\ref{fig:sens} shows, for some illustrative cases, which companion masses and periods raise \textsc{ruwe} above this threshold (panel a), and out to what distance this is possible (panel b); Appendix~\ref{app:sensitivity} derives the relevant expressions. Since the measurement error of each transit grows steeply for stars fainter than $G \approx 18$, the smallest detectable companion mass rises both with period and with apparent magnitude.

How far away a system can be detected therefore depends on how bright the WD is, and hence on its radius as well as its temperature. We illustrate this with WDs of $0.4$ and $0.8\msun$. At a few hundred parsecs only young, hot WDs are bright enough to pass the selection, so we show each mass at both $8\,000$ and $18\,000\,$K, temperatures that are high for WDs in general. For the $0.8\msun$ WD, we take absolute magnitudes from the carbon--oxygen cooling tracks of \citet{Bedard2020}. A $0.4\msun$ WD, however, cannot have formed from a single star within the age of the Galaxy, so it must have a helium core. Its helium core makes it larger than a carbon--oxygen WD of the same mass would be, so we take its radius from the helium-core sequences of \citet{Althaus2013}, and its surface brightness from \citet{Bedard2020} at the same temperature and surface gravity. A lower WD mass also gives a larger wobble for the same companion. For a NS companion, cool WDs therefore drop out of the selection between about $250$ and $370\,$pc, depending on their mass, whereas hot WDs remain detectable to about $400\,$pc at $0.8\msun$ and beyond $500\,$pc at $0.4\msun$ (Fig.~\ref{fig:sens}b). Beyond $300\,$pc, a selection of this kind thus finds mainly hot and/or low-mass WDs. For this reason, we treat the inner $300\,$pc and the $300\text{--}500\,$pc shell separately throughout.

Once the orbital period exceeds the baseline, \gaia{} alone sees only part of the orbit. Throughout this paper, we call an orbit \textit{closed} when the data constrain its period to within about a factor of two, and an \textit{open arc} when they provide only a lower limit on it (Section~\ref{sec:mcmc}). Positions from before and after the \gaia{} observations extend the baseline. They can turn an open arc into a closed orbit, and even when the arc stays open, they cover more of the orbit and so raise the lower limit on its period.

\subsection{When the companion is not dark}
\label{sec:light}

Everything so far assumes that the companion emits no light. A NS or BH is effectively dark, but a WD companion can contribute a significant fraction of the light. A late M dwarf would also add little light in the optical, but it would show up in the near-infrared (Section~\ref{sec:atm_results}). Light from a WD companion changes the inferred masses in two ways. First, \gaia{} measures the motion of the photocentre of the unresolved pair, not of the WD itself. If the companion contributes a flux ratio $S = F_2/F_1$ in the $G$ band, the measured astrometric mass function becomes \citep{Nelemans2026a}
\begin{equation}
\mathcal{A}_{2,{\rm obs}} = (M_1 + M_2)^{1/3}\left|\frac{M_2}{M_1 + M_2} - \frac{S}{1 + S}\right|.
\label{eq:a2_light}
\end{equation}
In most cases, the photocentre therefore moves less than the WD would on its own. Second, a fit with a single WD reads the combined light of two stars as one WD with a larger radius, and hence a lower mass. Both effects make the masses inferred for a dark companion too low. Light from a WD companion therefore cannot make it masquerade as a NS or BH. If anything, it hides how massive the companion is.

There is one exception, and one important caveat. The exception arises when the companion is nearly as bright as the primary, so that the photocentre lies on the companion's side of the centre of mass ($S > M_2/M_1$). This needs a companion that is lighter than the primary yet nearly as bright, such as a low-mass helium-core WD. The caveat is that a companion heavier than any single WD could still be a close pair of WDs, so that the system is a hierarchical triple. Tight WD+WD binaries have already masqueraded as NSs among \gaia{} DR3 candidates \citep{ElBadry2026_WDNS}. Our analysis of the companions (Section~\ref{sec:classes}) therefore proceeds in two stages. We first assume that every companion is dark and ask whether its orbit requires a mass above that of any WD. We then drop this assumption and ask which combinations of two luminous WDs could reproduce both the orbit and the photometry.

\section{The sample}
\label{sec:sample}
\label{sec:funnel}

\subsection{Selection}

The aim of our selection is to find WDs whose excess astrometric scatter comes from an unseen companion. Such systems are rare among stars with high \textsc{ruwe}. Unresolved optical doubles, close luminous WD+M-dwarf binaries and crowded fields outnumber them by orders of magnitude. Light from a companion or a neighbour moves the \gaia{} photocentre away from the WD, and so either dilutes a genuine orbit or mimics one. This can be corrected only by modelling the blend \citep{Nelemans2026a} or, for a compact binary whose light varies, by tracking the motion of the photocentre at its photometric period \citep{Munday2026_V407Vul}. We therefore aim for a pure sample, in which all of the light comes from the WD, at the cost of completeness.

The selection proceeds in seven steps, summarised in Table~\ref{tab:cuts}. Step 1 selects WDs within $500\,$pc that show excess astrometric scatter. Steps 2, 4 and 5 remove sources contaminated by light from nearby stars, and step 3 removes sources that already have a DR4 catalogue orbit. Step 6 removes WDs with luminous main-sequence companions. Finally, step 7 keeps only those WDs whose residuals are explained by orbital motion. We chose all thresholds to remove contaminants, rather than optimising them, so other reasonable values would give a somewhat different sample. We now explain the reasoning behind each of the first six steps. Step 7 is part of the astrometric analysis and is described in Section~\ref{sec:blend}.

\begin{table*}
\centering
\caption{The selection steps, with the number of sources that survive each step in the two distance shells. The last column (Parity) gives the number of the $52$ closed-orbit WD+NS/BH candidates of \citet[their tables~A.1 and~A.2]{Nelemans2026b} that pass each step (Section~\ref{sec:parity}). In step 7, $F_{\rm orb}$ measures how much better an orbit fits the \gaia{} transits than a single star does, a non-blend has $F_{\rm orb} > 3\,F_{\rm blend}$, and $P_{5\%}$ is the $5\,$per cent lower bound on the period (Section~\ref{sec:blend}).}
\label{tab:cuts}
\footnotesize
\setlength{\tabcolsep}{3.15pt}
\begin{tabular}{cllrrrr}
\hline
Step & Physical contaminant mitigated & Exact \gaia{} DR4 / SED criterion & $0\text{--}300\,$pc & $300\text{--}500\,$pc & Total & Parity \\
\hline
1 & Non-WDs, faint/sparse, single stars & $\varpi > 2\,$mas, $\varpi/\sigma_\varpi > 8$, $G < 20.5$, $N_{\rm AL} > 120$, & $136\,656$ & $1194$ & $137\,850$ & $52/52$ ($100\%$)$^a$ \\
  & & $M_G > 8.6 + 3.2(G_{\rm BP}-G_{\rm RP})$, $\textsc{ruwe} > 1.25$ & & & & \\
2 & Partially resolved optical doubles & \texttt{multi\_peak}$=0$, \texttt{odd\_win}$=0$, \texttt{harm\_amp}$<0.25$ & $664$ & $22$ & $686$ & $47/52$ ($90\%$)$^b$ \\
3 & Closed NSS orbits ($\porb \lesssim 5.5\,$yr) & Absent from \texttt{nss\_two\_body\_orbit} & $650$ & $22$ & $672$ & $0/52$ (by design)$^a$ \\
4 & Unresolved prism blends / red stars & $1.0 < C < 1.5$ (\texttt{phot\_bp\_rp\_excess\_factor}) & $207$ & $16$ & $223$ & $45/52$ ($87\%$) \\
5 & Scan-window neighbour contamination & No other \gaia{} DR4 source within $3.5\,$arcsec & $50$ & $13$ & $63$ & $42/52$ ($81\%$) \\
6 & Cool red interlopers / WD+M pairs & Blackbody SED ($T_{\rm bb}>4000\,$K, $R_{\rm bb}<0.030\rsun$, & $35$ & $13$ & $48$ & Not tested$^c$ \\
  & & $M_{\rm MS}\le 0.14\msun$) & & & & \\
7 & Blends, $1\,$yr aliases, weak noise & $F_{\rm orb} \ge 18$, non-blend, $P_{5\%} \ge 2.5\,$yr (posterior) & 22 & 6 & 28 & n/a$^d$ \\
\hline
\end{tabular}
\\[3pt]
\parbox{0.96\textwidth}{\footnotesize $^a$Tested on the $M_G$ and $N_{\rm AL} > 120$ cuts only (omitting the \textsc{ruwe}, parallax, and $G$ cuts), which retain $52/52$ of \citet{Nelemans2026b}. In \gaia{} DR4, sources whose adopted solution is an orbit have \texttt{gaia\_source.ruwe} set to \texttt{NaN} ($28/52$) or below $1.25$ ($21/52$). The other three have $\textsc{ruwe} = 1.29\text{--}2.45$; like all 52, they are removed at step~3. $^b$$50/52$ ($96\%$) pass \texttt{multi\_peak}$=0$ and \texttt{odd\_win}$=0$, and $19/22$ ($86\%$) of those with finite \texttt{ipd\_gof\_harmonic\_amplitude} pass $< 0.25$ (against $15/22 = 68$ per cent at a stricter $< 0.12$ cut). The parity test allows the $30/52$ NSS sources with unset \texttt{ipd\_gof\_harmonic\_amplitude} to pass, whereas the main selection rejects unset values (which occur mainly for accepted NSS solutions). $^c$The blackbody SED and main-sequence companion cut needs multi-band UV-to-near-IR photometry for each star, which we did not assemble for the 52. $^d$The orbit criteria are designed for open arcs, and many of the closed orbits have periods below the $2.5\,$yr limit of criterion (iii).}
\end{table*}

\begin{figure*}
\centering
\includegraphics[width=0.98\textwidth]{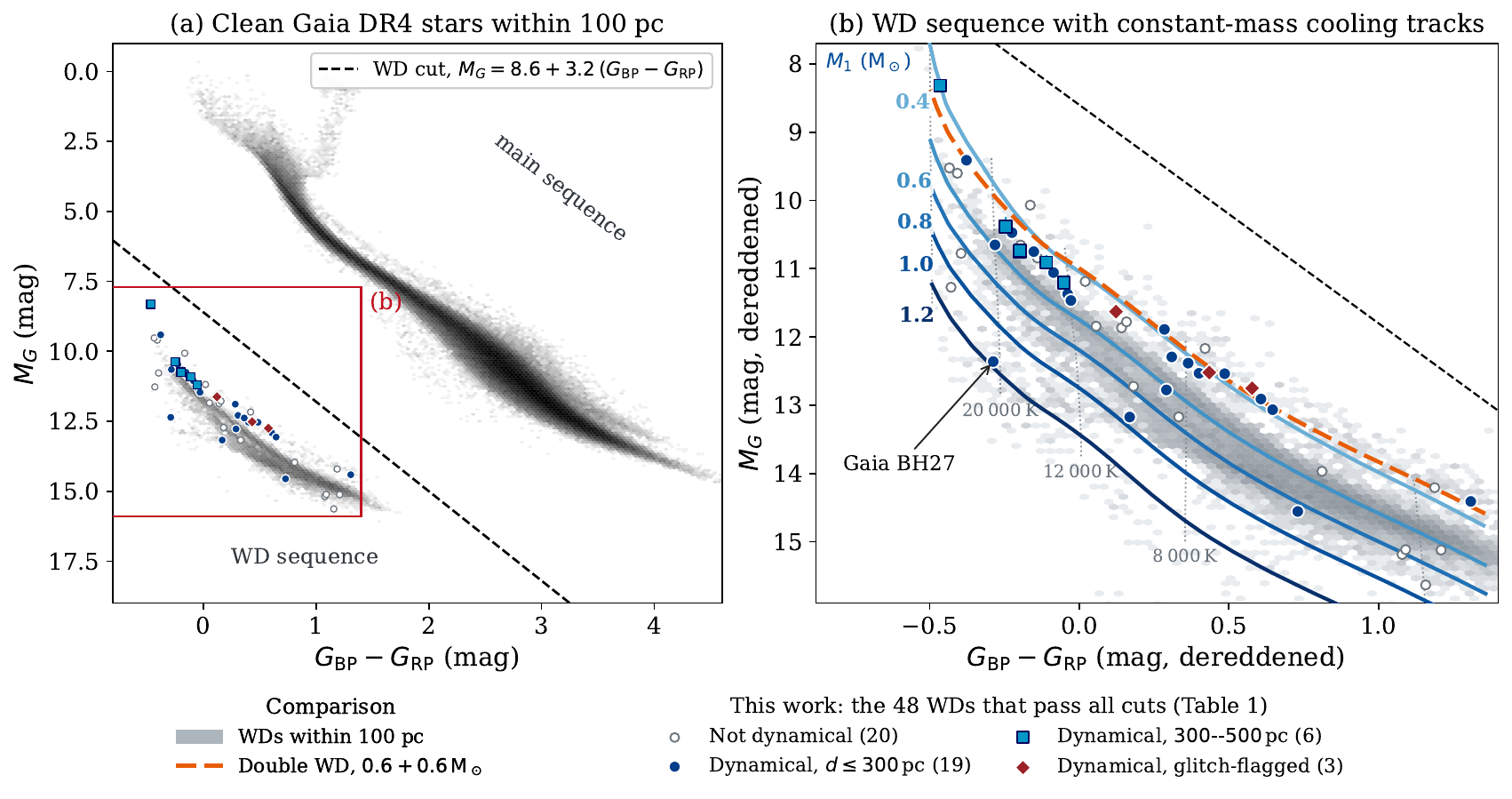}
\script{fig1_cmd_500pc.py}
\caption{\gaia{} DR4 colour--magnitude diagrams. \textit{(a)} For comparison, all stars within $100\,$pc that pass the photometric and astrometric quality cuts of \citet{GaiaCollab2018_HRD}, with $\textsc{ruwe} < 1.4$ (grey scale). These are not our parent sample, which extends to $500\,$pc (Table~\ref{tab:cuts}). The dashed line is the WD cut of \citet{Nelemans2026b} (equation~\ref{eq:wdcut}), and the red box marks panel (b). Coloured symbols mark our sample, the $48$ photometrically single WDs that pass all the cuts of Table~\ref{tab:cuts}, with the symbols of panel (b). \textit{(b)} The WD sequence, with the density of the $100\,$pc WDs in grey. Solid curves are cooling tracks of constant mass, with a helium core at $0.4\msun$ \citep{Althaus2013} and a carbon--oxygen core above \citep{Bedard2020}, and dotted curves are lines of constant $\teff$, both for hydrogen atmospheres \citep{Bedard2020}. Our 48 WDs are dereddened with the $E(B-V)$ of their atmosphere fits (Section~\ref{sec:atm}) and the coefficients of \citet{Casagrande2018}, and placed at their orbital distance if they are dynamical binaries (Section~\ref{sec:funnel_results}) and at their parallax distance otherwise. The error bars show the distance uncertainty. The dashed orange curve is an unresolved pair of $0.6\msun$ WDs with equal $\teff$, which has the colour of one and is $0.75\,$mag brighter. Fitted as a single WD, such a pair would appear to have $0.40$ to $0.46\msun$. A WD's position between the tracks gives its radius and hence, with $\teff$, its photometric mass. Our atmosphere fits use the full SED and XP spectrum rather than this diagram alone. Most of our WDs lie above the ridge of the $100\,$pc sequence, as expected from the selection (Section~\ref{sec:diag}) and from any light of a companion WD (Section~\ref{sec:pop}).}
\label{fig:cmd}
\end{figure*}

\textit{Step 1: WDs with excess astrometric scatter within $500\,$pc.} We start from \gaia{} DR4 sources with parallaxes $\varpi > 2\,$mas that are bright enough ($G < 20.5$), and have enough good along-scan observations ($N_{\rm AL}$, \texttt{astrometric\_n\_good\_obs\_al}), for reliable transit astrometry. We also require $\varpi/\sigma_\varpi > 8$, which keeps the error that the parallax contributes to the absolute magnitude $M_G$ below $0.3\,$mag, so that few distant stars scatter into the WD region of the colour--magnitude diagram. This is strict near $500\,$pc, where it removes some of the faintest WDs, and a lower threshold would be equally defensible. Both the distance limit and the division into shells at $300\,$pc use the single-star parallax, which unmodelled orbital motion can bias. A binary may therefore belong to the other shell at its orbital distance, and binaries within $500\,$pc can fall outside the cut. To separate WDs from main-sequence stars and hot subdwarfs, and to match the closed-orbit census, we adopt the colour--magnitude cut of \citet{Nelemans2026b} (dashed line in Fig.~\ref{fig:cmd}),
\begin{equation}
M_G > 8.6 + 3.2\,(G_{\rm BP} - G_{\rm RP}).
\label{eq:wdcut}
\end{equation}
Requiring $\textsc{ruwe} > 1.25$ then keeps sources with significant excess scatter about their single-star fit \citep{Lindegren2021}, as in searches for candidate unresolved double WDs \citep{Korol2022} and, using the related astrometric excess noise, candidate X-ray binaries \citep{Gandhi2022}. How \textsc{ruwe} responds to orbital motion depends on the \gaia{} scanning law, and has been studied with simulated binaries observed with that scanning law \citep{Penoyre2020,Belokurov2020,Penoyre2022,ElBadry2024_selfunc}. Because the single-star solution absorbs much of a slow orbit (Section~\ref{sec:sensitivity}), \textsc{ruwe} loses sensitivity at long periods. A simple test with the scan pattern of each target shows that a direct fit for acceleration detects such orbits more readily, so our sample is incomplete for faint WDs at long periods. Indeed, within $300\,$pc eight WDs with DR4 acceleration solutions \citep{Arenou2026} pass all of steps 1 to 4 except the \textsc{ruwe} cut: DR4 detects their acceleration, but their \textsc{ruwe} stays below $1.25$.

\textit{Step 2: Partially resolved doubles.} A luminous companion $0.1\text{--}1\,$arcsec away distorts the one-dimensional image that \gaia{} records along the scan (its line-spread function, LSF). The distortion depends on the scan angle and the flux ratio, and it raises \textsc{ruwe} without any orbital motion. We remove such partially resolved doubles with three image parameters (\texttt{ipd\_frac\_multi\_peak}, \texttt{ipd\_frac\_odd\_win} and \texttt{ipd\_gof\_harmonic\_amplitude}). This cut alone removes over $99\,$per cent of the sources selected in step 1. Their astrometry could be recovered only by modelling how the blended photocentre shifts with scan angle \citep{Fabricius2021,Lindegren2021}, which we leave to future work. Companions too faint to disturb the image are dealt with by steps 4 and 6.

\textit{Step 3: No DR4 catalogue orbit.} Since we are looking for the wide orbits that the DR4 catalogue misses, we remove sources that already have an accepted \texttt{nss\_two\_body\_orbit} solution.

\textit{Step 4: Unresolved blends.} \gaia{} measures the BP and RP fluxes in a $3.5 \times 2.1\,$arcsec window, much wider than the $G$-band LSF, so light from nearby sources inflates the BP/RP flux-excess factor $C = (I_{\rm BP} + I_{\rm RP})/I_G$ \citep{Riello2021}. This catches companions closer than $\approx 0.1\,$arcsec, as well as faint neighbours, that leave the $G$-band image intact. Because the BP and RP passbands overlap, an unblended source has $C$ slightly above unity. Values below unity indicate corrupted or over-subtracted BP/RP fluxes, and high values indicate blended spectra or red companions.

\textit{Step 5: Isolation.} A background star within a few arcseconds can enter the \gaia{} astrometric window at some scan angles and mimic slow curvature. We therefore reject any target with another \gaia{} DR4 source within $3.5\,$arcsec, the long side of the BP/RP window, so that no catalogued neighbour can fall into that window either. This is conservative: a smaller rejection radius would keep more WDs, at the cost of more blends.

\textit{Step 6: No luminous companion.} Very cool objects with noisy colours, and unresolved WD+M-dwarf pairs, can still fall into the WD region of the colour--magnitude diagram. We therefore fit a single blackbody to the multi-band photometry of each star at its parallax distance, and require $T_{\rm bb} > 4000\,$K and $R_{\rm bb} < 0.030\rsun$. We also require the photometry to exclude main-sequence companions more massive than $0.14\msun$: adding the light of such a star to the blackbody must overshoot the observed flux in at least one band by more than three times its uncertainty. Where only \gaia{} photometry exists, a near-infrared excess cannot be tested. This step excludes luminous main-sequence companions, but neither a second WD nor a brown dwarf. The full WD atmosphere fits come later (Section~\ref{sec:atm}).

Table~\ref{tab:cuts} gives the number of sources left after each step. Of the $137\,850$ sources selected in step 1, $223$ pass steps 2 to 4, $63$ of these are isolated, and $48$ also pass step 6. These 48 WDs form our sample. Fig.~\ref{fig:cmd} shows where they lie in the colour--magnitude diagram.

\subsection{Genuine binaries removed by the cuts}
\label{sec:parity}

A selection built for purity may also discard genuine binaries. To estimate how many, we passed the $52$ closed-orbit WD+NS/BH candidates of \citet{Nelemans2026b} through the same cuts (last column of Table~\ref{tab:cuts}). The test shows two things.

First, a \textsc{ruwe} selection does not duplicate the NSS catalogue; it picks up where the catalogue orbits stop. \textsc{ruwe} measures the scatter about the single-star solution, and for most sources whose adopted DR4 solution is an orbit, the main \gaia{} catalogue gives either no \textsc{ruwe} at all (28 of the 52) or a value below $1.25$ (21).

Second, the point-source cuts remove few of these binaries, and only those that show light from another source, which is exactly what the cuts are designed to remove. All 52 pass the colour--magnitude and $N_{\rm AL}$ cuts of step~1 (excluding the \textsc{ruwe}, parallax and $G$ cuts, which we do not apply in this test). The image-purity and flux-excess cuts then remove seven: five have a distorted image, and two have a flux excess above the limit of step~4 ($C = 1.55$ and $1.67$). These seven may well be genuine binaries, but the extra light affects their astrometry. One caveat applies to step 2: DR4 leaves \texttt{ipd\_gof\_harmonic\_amplitude} unset for 30 of the 52 NSS sources, and we allow these to pass in this test, whereas the main selection rejects them. Of the 22 with finite values, 19 pass.

The isolation cut keeps 42 of the remaining 45 closed-orbit candidates, but only 63 of the 223 sources of our own selection that reach this step (Section~\ref{sec:funnel}). This difference is expected. A neighbour can itself raise \textsc{ruwe}, so a selection on \textsc{ruwe}, unlike one on catalogue orbits, collects many sources with neighbours.

\section{Analysis}
\label{sec:methods}

For each WD in the sample, the analysis proceeds in three stages. We first establish whether its excess scatter is really caused by orbital motion (Section~\ref{sec:blend}). For the WDs where it is, we fit the orbit, using archival ground-based positions wherever possible to extend the baseline (Section~\ref{sec:mcmc}). Finally, we measure the mass of the WD itself, which converts the orbit into a companion mass (Section~\ref{sec:atm}).

\subsection{Orbital motion versus other causes of excess scatter}
\label{sec:blend}

Orbital motion is not the only possible cause of a high \textsc{ruwe}. An unresolved neighbour elongates the image in a fixed direction on the sky, which shifts the measured position by an amount that depends on the scan angle, and a single bad transit adds scatter too. For each WD, we therefore ask whether an orbit explains its residuals clearly better than these alternatives.

To answer this question, we use the DR4 epoch astrometry. We downloaded the \gaia{} DR4 \texttt{EPOCH\_ASTROMETRY} tables through ESA DataLink for every WD in the sample, and kept the along-scan positions $w_i$ that were used in the astrometric solution (\texttt{agis\_used}), together with their formal uncertainties $\sigma_{w,i}$ and scan position angles $\psi_i$, as in other analyses of DR4 epoch astrometry \citep{Hernandez2026_DR4,Arenou2026,GaiaCollab2026_BH,ElBadry2026_BH27,Knigge2026_TCrB,Gandhi2026_MWC656}. We then fit these transits with four models, each of which contains the single-star model as a special case:
\begin{enumerate}
\item a single star moving with constant proper motion and parallax ($\mathcal{H}_{\rm 5p}$, five parameters);
\item a star with constant acceleration on the sky ($\mathcal{H}_{\rm acc}$, seven parameters);
\item a static blend ($\mathcal{H}_{\rm blend}$, nine parameters), which adds terms in $\cos 2\psi$, $\sin 2\psi$, $\cos 3\psi$ and $\sin 3\psi$ to describe an image elongation that is fixed on the sky;
\item a Keplerian orbit ($\mathcal{H}_{\rm orb}$, twelve parameters: the five single-star parameters, the period, eccentricity and time of periastron, and the four Thiele--Innes elements, which describe the size and orientation of the orbit; Section~\ref{sec:mcmc}).
\end{enumerate}
A genuine binary should be fitted much better by the orbit than by the single star, and also better than by the static blend.

To quantify ``much better'', we compare each richer model, with $k$ parameters fitted to $N_{\rm tr}$ transits, with the single-star model through the $F$-statistic
\begin{equation}
F = \frac{(\chi^2_{\rm 5p} - \chi^2_k)/(k - 5)}{\chi^2_k/(N_{\rm tr} - k)}.
\label{eq:fstat}
\end{equation}
This is the drop in $\chi^2$ per added parameter, divided by the $\chi^2$ per degree of freedom that the richer model leaves. Normalising in this way ensures that underestimated transit errors do not inflate $F$. For the linear models ($F_{\rm acc}$ with $k = 7$ and $F_{\rm blend}$ with $k = 9$), pure noise gives $F \approx 1$ and a real signal $F \gg 1$. For the orbit ($F_{\rm orb}$ with $k = 12$), we maximise $F$ over period ($1.5\,$d to $12.3\,$yr), eccentricity ($e \leq 0.9$) and time of periastron, so even pure noise yields a median $F_{\rm orb} \approx 3.2$.

We accept a WD as showing orbital motion if it meets three criteria. (i) $F_{\rm orb} \ge 18$. For Gaussian errors and a linear model, $F$ would follow the Fisher distribution with $(k - 5, N_{\rm tr} - k)$ degrees of freedom, and this threshold would correspond to $p < 10^{-9}$ for the $48\text{--}126$ transits involved. Because $F_{\rm orb}$ is maximised over the search, and the errors have non-Gaussian tails, we treat it only as an empirical threshold, and test it with simulations (Section~\ref{sec:funnel_results}). (ii) $F_{\rm orb} > 3\,F_{\rm blend}$, so that time-varying curvature explains the residuals far better than a static blend. (iii) The $5\,$per cent lower bound on the period must be at least $2.5\,$yr, which rejects annual aliases coupled to the parallax and noisy short-period solutions. We test these criteria with simulated stars that have the real \gaia{} sampling and residual scatter of the sample, using either Gaussian noise or each star's own residuals in random order, with and without injected orbits. For every accepted system, we also check whether the residuals of the orbit fit correlate with colour, or differ between \gaia{}'s two fields of view \citep[as in][]{Knigge2026_TCrB}.

Finally, a single outlying transit can inflate both the scatter and the apparent curvature, so systems that need a large excess jitter (Section~\ref{sec:mcmc}) receive a further check. A single outlier makes the normalised residuals heavy-tailed, so we first test whether they are Gaussian with a Shapiro--Wilk test \citep{ShapiroWilk1965}. We then compare pairs of transits taken a few hours apart by the two fields of view at nearly the same scan angle (same-spin pairs), which should agree if the outlier reflects a genuine displacement of the star. We also recompute the acceleration statistics without the two transits with the largest normalised residuals. We flag a system as affected by a single-transit glitch if its non-Gaussian residuals come from one transit that its same-spin partner does not confirm, and keep it only if strong multi-year acceleration remains without these two transits. We keep all transits in the orbit fits. As a test, we refitted every system without the transits that lie more than three robust standard deviations from a reference orbit ($37$ of $2220$ transits, in $21$ systems). No orbit changed between closed and open and no system changed class (Section~\ref{sec:classes}).

\subsection{Joint orbit fits with archival astrometry}
\label{sec:mcmc}

An arc of $5.5\,$yr leaves the period, eccentricity and companion mass strongly correlated, so that the inferred mass can depend heavily on the priors (Section~\ref{sec:sys}). Positions measured years before and after the DR4 observations break much of this degeneracy. Like \citet{ElBadry2026_BH27}, we therefore fit every WD with orbital motion north of $\delta = -30.5^\circ$, the southern limit of Pan-STARRS1 (PS1), jointly with archival ground-based positions. These come from SDSS DR16 ($1999\text{--}2008$; \citealt{Ahumada2020_SDSS16,Pier2003}), PS1 DR2 ($2009\text{--}2015$, $izy$ bands; \citealt{Chambers2016_PS1}) and ZTF DR24 ($2020\text{--}2026$, $r$ and $i$ bands; \citealt{Masci2019_ZTF}). Systems farther south rely on \gaia{} DR4 alone. We tie the PS1 and ZTF positions to the \gaia{} DR4 frame using nearby reference stars whose single-star solutions fit well ($\textsc{ruwe} < 1.15$), bin the detections by year, and apply survey-specific outlier clipping and error floors (Appendix~\ref{app:archival}). Parallax factors are evaluated at every archival epoch, so that the five astrometric parameters and the orbit are fitted in one frame.

The archival positions are only useful if their systematic errors are under control. Any colour difference between the WD and its reference stars leaks into the orbit through atmospheric refraction, which displaces ground-based positions towards the zenith, more strongly in blue light than in red. A WD that is bluer than its reference stars is therefore displaced relative to them by $\kappa \tan z$, where $z$ is the zenith distance and $\kappa$ depends on the colour of the WD, the filter and the site \citep{Filippenko1982,Kaczmarczik2009,White2022}. We use only the $r$ band and redder filters, where the effect is smaller, and subtract from every archival position the displacement predicted from the $\teff$ of the WD (Section~\ref{sec:atm}). The prediction treats the WD and the reference stars as blackbodies, the latter at $5000\,$K, and assumes that the images were taken near the meridian, so that the shift lies along declination. For hot WDs far from the zenith it reaches $39\,$mas in ZTF, about twice the error floor of a ZTF annual bin, but stays below $3\,$mas in PS1 $izy$. We do not correct the shift in right ascension, which can exceed the declination shift for exposures taken off the meridian near the zenith. Rather than fitting a refraction term in each band \citep{ElBadry2026_BH27}, which for ZTF would be as uncertain as the shift itself, we predict it. Two tests support the prediction. First, detections of a star in different PS1 filters in the same year share the same orbital displacement, so their differences isolate $\kappa$. Relative to $izy$, they give $\kappa = 39 \pm 5\,$mas in $g$ and $11 \pm 3\,$mas in $r$, against $43$ and $9\,$mas predicted. Second, fits to the uncorrected positions with a free declination offset for ZTF return offsets that follow the prediction ($\chi^2 = 31.1$ for 20 values, against $52.9$ for no offset), with a best-fitting scale factor of $0.83 \pm 0.17$. Appendix~\ref{app:priors} gives the masses obtained without the correction.

We fit the \gaia{} transits and the archival annual bins jointly, with a Gaussian likelihood that weights each measurement $i$ by $w_i = [\sigma_i^2 + \sigma_{\rm jit}^2\,\mathbb{I}_{\rm Gaia}]^{-1}$. Here $\sigma_i$ is the formal uncertainty of a \gaia{} transit ($\sigma_{\rm AL}$) or of an archival bin, $\sigma_{\rm jit}$ is a free excess jitter, and $\mathbb{I}_{\rm Gaia}$ is $1$ for \gaia{} transits and $0$ otherwise. An archival bin carries a few thousandths or less of the weight of a single transit, so the archival data barely change the fit to the \gaia{} arc itself. Their role is to provide a long lever arm.

The choice of priors needs some explanation, because for open arcs it matters a great deal. The orbit can be described by the Thiele--Innes elements $(A, B, F, G)$, which combine the size of the orbit, $a_0$, with its orientation, given by the inclination $i$ and the angles $\omega$ and $\Omega$. In this representation, the model is linear in the four Thiele--Innes elements and in the five single-star parameters $(\Delta\alpha^*_0, \Delta\delta_0, \mu_{\alpha^*}, \mu_\delta, \varpi)$; only $(\porb, e, \phi_0, \sigma_{\rm jit})$ enter non-linearly \citep{WrightHoward2009,Lucy2014}. With a broad Gaussian prior on the linear parameters, they can be integrated out analytically \citep{Hogg2020_Gauss}, as The Joker does for RV orbits \citep{PriceWhelan2017}. This makes the fits fast. However, such a prior is not uninformative \citep{PriceWhelan2020}. Each Thiele--Innes element is of order $a_0$ times a trigonometric function of the orientation angles, so $a_0$ plays the role of a radius in the four-dimensional space of $(A, B, F, G)$. A prior that is roughly flat in this space, as a broad Gaussian is near its centre, therefore behaves like a uniform distribution of points in four dimensions: most of its probability lies at large ``radii''. Expressed in terms of the physical parameters, its density in $(a_0, \cos i, \omega, \Omega)$ is proportional to $a_0^3 \sin^2 i$ \citep{Hobbs2026}, so it strongly favours large orbits and, more mildly, edge-on ones. When the data fix the size of the orbit, as for a closed orbit, this hardly matters. For an open arc, whose size the data leave poorly constrained, it pushes the fit towards large orbits and hence massive companions (Section~\ref{sec:sys}).

We therefore use the Gaussian prior only to generate samples efficiently, and then reweight each sample to our adopted physical priors. This prior swap, a form of importance sampling, is a standard technique \citep[e.g.][]{Neiswanger2017}, and it works here because the effective sample size remains large. In practice, we evaluate the marginal likelihood on an adaptively refined grid in $(\ln\porb, e, \phi_0, \ln\sigma_{\rm jit})$, draw the non-linear parameters from this grid and the linear ones from their exact conditional distributions, and weight each draw by the ratio of the physical prior to the Gaussian one. The physical priors are log-uniform in $M_2$ over $0.01\text{--}100\msun$, isotropic in orientation (uniform in $\cos i$, $\omega$ and $\Omega$), log-uniform in $\porb$ over $1\text{--}100\,$yr, uniform in $e$ over $0\text{--}0.95$ and in orbital phase $\phi_0$, and log-uniform in $\sigma_{\rm jit}$ over $0.005\text{--}3\,$mas. Position, proper motion and parallax have very broad priors, with $\varpi > 0.2\,$mas, because their catalogue values absorb part of the orbital motion (Section~\ref{sec:sensitivity}) and must be fitted together with the orbit. Every fit was run twice with independent random seeds. Each run has an effective sample size above $16\,000$, and the $5\,$per cent lower limits on $M_2$ agree between the two runs to $1\text{--}2\,$per cent. We convert the Thiele--Innes elements of each draw to $(a_0, i, \omega, \Omega)$, and obtain $\aast$ from $a_0$, $\varpi$ and $\porb$ (Section~\ref{sec:basics}).

Finally, we call an orbit \textit{closed} when the data fix its period to within a factor of two, that is, when the $90\,$per cent credible interval satisfies $P_{95\%}/P_{5\%} < 2$. For closed orbits we report the median and $68\,$per cent credible interval of each parameter. For open arcs we report $5\,$per cent lower bounds ($P_{5\%}$, $\mathcal{A}_{2,5\%}$, $M_{2,\min}$). Appendix~\ref{app:priors} tests how these results change under other priors. We name individual systems by their ICRS designations (\texttt{WD\,JHHMM$\pm$DDMM}, following \citealt{GentileFusillo2021}), except Gaia\,BH27.

\subsection{White dwarf masses}
\label{sec:atm}

We obtain the mass of each WD with the photometric technique (Section~\ref{sec:basics}). The SED consists of the externally calibrated \gaia{} DR4 BP/RP spectrum (\texttt{XpContinuousMeanSpectrum}, $360\text{--}960\,$nm; hereafter the XP spectrum) and UV-to-mid-infrared photometry from GALEX, SDSS, Pan-STARRS1, SkyMapper DR4, DES DR2, APASS DR9 \citep{Henden2016}, VISTA VHS, 2MASS and CatWISE2020/unWISE, all converted onto the AB system with standard error floors (Appendix~\ref{app:archival}). We fit the XP spectrum and the photometry at $\lambda < 2.5\,\mu$m jointly, but not the WISE $W1$ and $W2$ bands, whose $6\,$arcsec beam is prone to confusion (Appendix~Fig.~\ref{fig:sed_atlas}). We redden the models with the $E(B-V)$ of the 3D dust map of \citet{Edenhofer2024} at the position and distance of each star, and fit for $\teff$ and the angular radius.

Two further details matter for the precision of the masses. First, the photometric radius, and hence $M_1$, scales with distance, so we fit at the orbital distance $d_{\rm orb}$ obtained from the orbit fits rather than at the single-star distance, which orbital motion can bias by several times its formal error. All distances use parallaxes corrected for the DR4 parallax zero-point (\texttt{tentative\_parallax\_bias}), which for our WDs is $-0.02$ to $-0.07\,$mas, or about $1\,$per cent of the parallax. Second, we compare models and data in the same space, by projecting every model spectrum onto the truncated basis functions of the \gaia{} DR4 XP spectra with \texttt{GaiaXPy} \citep{DeAngeli2023}.

For the model atmospheres we use the 3D hydrogen-rich (DA) spectra of \citet{Tremblay2013,Tremblay2015} and the helium-rich (DB, DBA and DC) spectra of \citet{Cukanovaite2021}. Since most WDs are DAs, we adopt the DA solution unless a helium-rich model fits better by $\Delta\chi^2 \geq 6$. Appendix~\ref{app:archival} describes the grids and how we compute synthetic photometry from them.

The cooling tracks then link the fitted radius to a mass. Above $0.45\msun$ we use the carbon--oxygen tracks of \citet{Bedard2020}. Below it, where a WD most likely has a helium core (Section~\ref{sec:sensitivity}), we use for all atmosphere types the helium-core sequences of \citet{Istrate2016}, with element diffusion and rotational mixing at $Z = 0.02$, up to $0.32\msun$, and those of \citet{Althaus2013} between $0.32$ and $0.45\msun$. We keep only the cooling branch after the last hydrogen shell flash, and interpolate linearly in $\logg$ between the helium-core and carbon--oxygen tracks from $0.435$ to $0.45\msun$. Because this bridge spans a much wider range in $\logg$ than in mass, it tends to place primaries near the transition, between $0.435$ and $0.45\msun$. Their true masses may be a few hundredths of a solar mass higher, which would raise their companion masses by only about $3\,$per cent.

The uncertainties on $M_1$ combine the statistical errors of the fit, the uncertainty in the reddening and the calibration terms of \citet{Liebert2005}, $1.4\,$per cent in $\teff$ and $0.042\,$dex in $\logg$, propagated through the mass--radius relation, with a floor of $0.02\msun$ that matters mainly in the bridge between the helium-core and carbon--oxygen tracks. At the orbital distance they are $0.02\text{--}0.04\msun$ (Table~\ref{tab:dyn}). For each orbital draw, we sample $M_1$ from the atmosphere solution at that draw's parallax and solve equation~(\ref{eq:a2}) for $M_2$, so that the uncertainty of the distance raises the errors on $M_1$ to $0.02\text{--}0.05\msun$, with a median of $0.03\msun$.

The same fits also tell us which cool stars could hide beside each WD. For this test, we refit the photometry of each WD together with a dwarf of fixed spectral type between M4 and L6 at the same distance, using the absolute magnitudes of \citet{Pecaut2013} and the colours of \citet{Best2018}. Here we also use $W1$, which the WD fits ignore, but only as an upper limit on the total flux, so that confusion in its large beam cannot mimic a companion. A spectral type is excluded if adding the dwarf raises $\chi^2$ by more than $9$, a $3\sigma$ rejection for Gaussian errors. Where the single-WD fit has $\chi^2_r > 1$, its errors are presumably underestimated, and a dwarf would then be excluded too easily. In such cases, we first divide $\chi^2$ by $\chi^2_r$, which scales up all errors until the single-WD fit is acceptable.

This test cannot exclude a second WD, however. We return to this problem in Section~\ref{sec:classes}, where we search for pairs of WDs that reproduce both the orbit and the photometry (see also Appendix~\ref{app:twowd}).

\section{Results}
\label{sec:results}

We now follow the sample through the analysis. We first identify the WDs that show orbital motion (Section~\ref{sec:funnel_results}) and examine their atmospheres (Section~\ref{sec:atm_results}). We then describe their orbits (Section~\ref{sec:dyn_sample}), ask what their companions are (Section~\ref{sec:classes}), and compare them with the closed DR4 orbits (Section~\ref{sec:diag}).

\subsection{White dwarfs showing orbital motion}
\label{sec:funnel_results}
\label{sec:nondyn}

Almost every \textsc{ruwe} outlier in the WD region of the colour--magnitude diagram is a contaminant. The image-purity cut alone removes nearly all of the $137\,850$ sources selected in step 1, and only $63$ isolated point sources survive the next three cuts (Table~\ref{tab:cuts}). Step 6 rejects 15 of these. All 15 are faint sources towards the Galactic centre, most likely background stars with spurious parallaxes (Appendix~\ref{app:rejects}). The remaining 48 photometrically single WDs form our sample (Fig.~\ref{fig:cmd}). Three of them have only \gaia{} photometry, so a near-infrared excess could not be tested, but none of these three turns out to show orbital motion.

The astrometric tests of Section~\ref{sec:blend} identify 28 of the 48 WDs as binaries with orbital motion (Table~\ref{tab:dyn}). Following the labels in our figures, we refer to these as the dynamical WDs. Contaminants thus outnumber the systems we keep by more than three orders of magnitude. Our simulations support the threshold of criterion (i). Pure noise exceeds it only once in $9600$ realisations, at a short period that criterion (iii) then rejects. Injected orbits that raise the scatter about the single-star solution by a factor of $2\text{--}3$ (as in all 28 accepted systems), or more, are recovered in $95\,$per cent of cases ($99\,$per cent above a factor of 3). Weaker signals are often missed: $52\,$per cent are recovered at a factor of $1.5\text{--}2$, and fewer than $2\,$per cent below $1.5$, so our sample is incomplete for such systems.

The 20 WDs rejected at step~7 fail on astrometric grounds alone. Most are annual aliases, static blends or noise, and four are faint sources towards the Galactic bulge (Appendix~\ref{app:rejects}). Seven of them, mostly aliases and blends, which the noise simulations do not model, pass criterion (i) and are removed only by criteria (ii) and (iii). Two others, WD\,J0838$-$7541 and WD\,J0016$+$1514, fall just below $F_{\rm orb} = 18$. The gap that separates them from the weakest accepted orbit therefore rests on these two objects alone. WD\,J0838$-$7541, whose $F_{\rm orb}$ is lowered by a single outlying transit, shows strong multi-year acceleration and may well be a genuine wide binary. We flag both for \gaia{} DR5.

A few of the accepted systems need care, and are flagged in Table~\ref{tab:dyn}. WD\,J2022$-$2013 falls marginally short of criterion (ii), but a constant acceleration already describes its residuals far better than a static blend, and its orbit closes once the archival data are added. Four systems need a large excess jitter. In three of them, this is due to a single outlying transit that its same-spin partner does not confirm, and strong multi-year acceleration remains when the two worst transits are removed. We keep these three, but flag them as affected by single-transit glitches. In the fourth, WD\,J1203$-$0351, the transits with the largest residuals have no same-spin partners, so this test cannot be made (Section~\ref{sec:classes}). Only WD\,J0945$-$4523 clearly fails one of the residual tests, with colour-correlated residuals and an offset between the two fields of view, while WD\,J2102$-$0545 shows a weaker colour correlation. Finally, WD\,J0335$-$4621 and WD\,J0945$-$4523 have their own DR4 acceleration solutions, whose parallaxes agree closely with our orbital distances, and Gaia\,BH27, WD\,J1210$+$7102 and WD\,J0335$-$4621 already had DR3 ones \citep{Halbwachs2023}.

\subsection{The white dwarfs}
\label{sec:atm_results}

The companion masses rest on the atmosphere fits, and the case for an unseen companion rests on what the photometry excludes, so we examine both before turning to the orbits. None of the $48$ WDs shows an optical or $K_s$-band excess over its single-WD model (Appendix~Fig.~\ref{fig:sed_atlas} shows the 28 dynamical WDs). Most fits are good, but a few are formally poor, with $\chi^2_r = 3\text{--}6$ (Table~\ref{tab:app_atm}). In particular, WD\,J0945$-$4523 sits at the $40\,000\,$K upper edge of the DA grid ($\chi^2_r = 4.8$), so its atmospheric mass is unreliable.

Most of the 28 dynamical WDs are best fitted by hydrogen-rich (DA) models, and the others by helium-rich ones. For the 21 systems without optical spectra, these types are therefore model selections rather than spectroscopic classifications. Gaia\,BH27 is a magnetic WD of type DQ \citep{ElBadry2026_BH27}; its carbon-dominated atmosphere is not covered by our grids, and we list the parameters of our helium-rich atmosphere fit instead (Table~\ref{tab:app_atm}). For WD\,J0012$-$6650, the type is ambiguous. Its helium-rich fit improves on the DA fit by less than our threshold (Section~\ref{sec:atm}), so we tabulate the DA solution, whereas \citet{Vincent2024} classify it as DC from its \gaia{} XP spectrum, with a probability of $0.81$, against $0.07$ for DA. Our helium-rich atmosphere fit at $7700\,$K would show no lines, consistent with a DC, and would lower $M_1$ from $0.49$ to $0.42\msun$, and $M_2$ with it.

As a check on the masses, we compared them with those of \citet{GentileFusillo2021} for the 27 dynamical WDs in their catalogue, refitting ours at their parallax distances for this purpose. Our masses are higher by a median of $0.03\msun$, with a scatter of $0.04\msun$, which we find reasonable given their typical uncertainty of $0.06\msun$. Their fits use the \gaia{} photometry alone, whereas ours also use the XP spectra and photometry from the UV to the near-infrared.

The photometry excludes luminous main-sequence companions throughout the sample. All 28 dynamical systems exclude every cool dwarf up to M6, most exclude all M dwarfs, and many exclude everything up to L6 (Table~\ref{tab:app_atm}). The dwarfs that remain allowed are all less massive than the dynamical lower limit on $M_2$, except in WD\,J0440$-$3245 (which excludes all tested types up to L6) and WD\,J2132$-$0943 (which excludes types up to L5). In these two systems, a substellar companion below the hydrogen-burning limit remains possible.

Seven of the 28 dynamical WDs, among them Gaia\,BH27, WD\,J1203$-$0351 and WD\,J1042$+$1231, have Dark Energy Spectroscopic Instrument (DESI) DR1 spectra \citep{DESICollab2025_DR1}, and all of these confirm a WD. A good SDSS DR18 spectrum of WD\,J1042$+$1231 also allows a check of its mass that does not rely on the parallax. Its Balmer lines give a single DA WD of $\teff = 19\,050\,$K, $\logg = 7.82$ and $0.54\msun$, in agreement with our photometric $0.53 \pm 0.02\msun$. The lines and the photometry give nearly the same surface gravity ($\logg = 7.82$ and $7.80$), but the lines give a temperature $10\,$per cent higher than the photometric $17\,360\,$K, an offset typical of DA WDs above about $14\,000\,$K \citep{GenestBeaulieu2019,Tremblay2019}. This hotter temperature accounts for most of the $10\,$per cent difference between the spectroscopic distance, $\approx 360\,$pc, and the orbital distance of $329\,$pc, and the SDSS flux calibration, about $5\,$per cent below our photometric model, for the rest. The spectrum also tests whether the light might instead come from an unresolved pair of similar WDs. As explained in Section~\ref{sec:light}, such a pair would masquerade as a single WD with a larger radius and a lower mass, but its lines would show the higher surface gravity of each component, $\logg \approx 8.0$ for two $0.6\msun$ WDs. The Balmer lines disfavour such a pair at $5.6\sigma$ from statistical errors alone (Appendix~Fig.~\ref{fig:sdss_balmer}), although part of this significance comes from the line cores, where non-LTE effects matter. The SDSS and DESI velocities of WD\,J1042$+$1231, taken ten years apart, also agree, as expected for a wide companion. They cannot exclude a short-period inner pair of similar WDs, however, whose two sets of lines would move in opposite directions and largely cancel. Time-resolved spectroscopy of the H$\alpha$ core would settle this.

\subsection{The orbits}
\label{sec:dyn_sample}

\begin{figure*}
\centering
\includegraphics[width=0.98\textwidth]{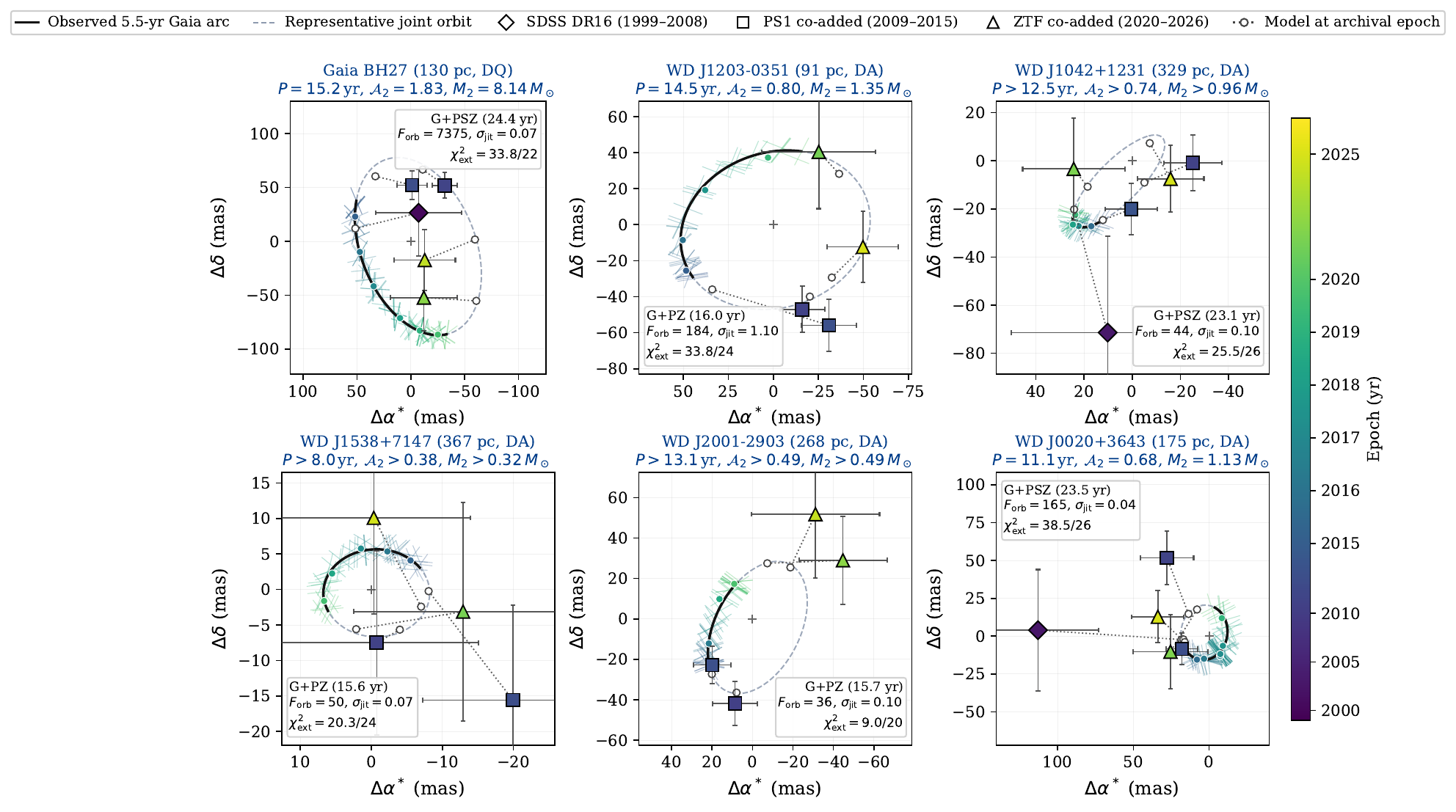}
\script{fig3_flagship_orbits_500pc.py}
\caption{Sky orbits of six systems from the joint fits, in the layout of \citet{Knigge2026_TCrB}. Coloured ticks show the individual \gaia{} DR4 along-scan constraints, coloured by epoch, filled circles the binned \gaia{} positions, and solid black curves the observed $5.5\,$yr \gaia{} arc. Dashed grey ellipses trace a representative joint orbit from near the centre of the posterior (Section~\ref{sec:mcmc}). For clarity, the archival positions (with the linear motion and parallax subtracted) are co-added into multi-year epochs and shown with their $1\sigma$ errors: diamonds for SDSS, squares for PS1, and triangles for ZTF, filled with the colour of their mean epoch. All annual bins enter the likelihood directly. Dotted lines join each archival position to the model position at the same epochs (open circles). The colour scale is stretched over the \gaia{} window ($2014.5\text{--}2020.2$). The corner boxes give $\chi^2_{\rm ext}$ of all archival bins at the best fit. Across the 20 systems with archival data, the annual bins give $\chi^2 = 203$ for $242$ ZTF values and $185$ for $216$ PS1 values. Top row: Gaia\,BH27, WD\,J1203$-$0351, and the open arc WD\,J1042$+$1231. Bottom row: the open arcs WD\,J1538$+$7147 and WD\,J2001$-$2903, and the closed massive double WD candidate WD\,J0020$+$3643.}
\label{fig:flagship}
\end{figure*}

The archival astrometry of Section~\ref{sec:mcmc} extends the baselines of the 20 dynamical WDs north of $\delta = -30.5^\circ$ to up to $26\,$yr, whereas the eight southern systems rely on \gaia{} DR4 alone. With the archival data, 13 of the 20 northern orbits close, with periods of $5\text{--}15\,$yr. None of them closes with the \gaia{} data alone. Two systems lie close to our boundary between closed and open orbits: WD\,J0126$+$7004 falls just outside it, and WD\,J2043$+$0843 just inside. Figure~\ref{fig:flagship} shows the joint sky orbits of six systems, and Appendix~\ref{app:atlas} those of the others.

WD\,J1203$-$0351 illustrates most clearly how the archival positions close an orbit. Within the \gaia{} window, many orbits fit the observed arc equally well, but outside it they diverge, and the \gaia{} data alone allow a companion anywhere from a massive WD to a BH. The PS1 and ZTF positions pick out one of these orbits and close it at $14.5\,$yr. Because the archival positions are much less precise than the \gaia{} transits, however, a handful of them can carry much of the weight. Six of the 13 closed orbits, WD\,J1203$-$0351 among them, close only with ZTF, and two (WD\,J2102$-$0545 and WD\,J2022$-$2013) close only once the refraction correction is applied (Table~\ref{tab:sens}; Section~\ref{sec:sys}). Overall, the archival positions scatter about the joint orbits as their errors imply, or somewhat less for the faintest WDs, so the error floors of Section~\ref{sec:mcmc} are conservative. The largest individual deviations each come from a single PS1 annual bin of two to four detections.

The orbits also differ in how much they depend on the priors. Under the alternative priors of Appendix~\ref{app:priors}, the closed orbits barely change, whereas the lower limits from open arcs shift by up to $\approx 30\,$per cent. These limits should therefore be read as prior-dependent lower limits rather than sharp floors.

Over two decades of data, the eccentricities of the closed orbits are measured, rather than set by the prior. All but one, Gaia\,BH27 and WD\,J1203$-$0351 included, have $e \leq 0.24$. The exception, the glitch-flagged WD\,J1213$+$3548, is poorly constrained. The eccentricities of the open arcs, by contrast, remain largely unconstrained.

\begin{table*}
\centering
\caption{The 28 WDs with orbital motion (dynamical WDs) within $500\,$pc, ranked by the astrometric mass function $\aast$ of the joint fits. Atm is the spectral type of the atmosphere fit, except for Gaia\,BH27, where we adopt the DQ classification of \citet{ElBadry2026_BH27}. Table~\ref{tab:app_atm} gives the \gaia{} DR4 \texttt{source\_id} of each system in the same row order. $d_{\rm 5p} = 1/\varpi_{\rm 5p}$ is the single-star distance and $d_{\rm orb} = 1/\varpi_{\rm orb}$ the orbital distance ($16\text{--}84\,$per cent interval), which can differ by several times the formal five-parameter uncertainty once the orbital motion is removed. Orbits come from the joint fits, or from \gaia{} alone for the 8 southern targets. The 13 closed orbits ($P_{95\%}/P_{5\%} < 2$) have two-sided $68\,$per cent intervals, and the 15 open arcs $5\,$per cent lower limits. All $M_2$ and $M_{1,{\rm atm}}$ assume a dark companion: they are lower limits with respect to companion light, which their errors do not include. Class (Section~\ref{sec:classes}): A, NS or BH required; B, undecided between a NS/BH and a WD; C, WD-mass companion, which may be dark or luminous. The last two columns give the \gaia{} along-scan rms before and after fitting the orbit ($\mathrm{rms}_{\rm 5p} \to \mathrm{rms}_{\rm orb}$) and the excess jitter $\sigma_{\rm jit}$. Flags: $^*$newly discovered in $300\text{--}500\,$pc; $^+$newly recovered within $300\,$pc via \texttt{harm\_amp}$<0.25$; $^\dagger$affected by a single-transit glitch, verified with same-spin transit pairs; $^\ddagger$retained despite failing one of the diagnostics (Section~\ref{sec:funnel_results}).}
\label{tab:dyn}
\footnotesize
\setlength{\tabcolsep}{1.75pt}
\begin{tabular}{rlrrrlclrrrccr}
\hline
\# & Designation & $d_{\rm 5p}$ & $d_{\rm orb}$ & $G$ & Atm & $M_{1,{\rm atm}}$ & Span (Srvs) & $\porb$ & $\aast$ & $M_2$ / $M_{2,\min}$ & Class & $\mathrm{rms}_{\rm 5p}\!\to\!\mathrm{rms}_{\rm orb}$ & $\sigma_{\rm jit}$ \\
 & & (pc) & (pc) & (mag) & & ($\msun$) & & (yr) & ($\msun^{1/3}$) & ($\msun$) & & (mas) & (mas) \\
\hline
1 & \textbf{Gaia\,BH27} & 112 & $130\pm1$ & 17.95 & DQ & $1.25 \pm 0.02$ & 24.4y (G+PSZ) & $15.2\pm0.7$ & $1.83_{-0.09}^{+0.10}$ & $8.14_{-0.95}^{+1.10}$ & A & $7.26 \to 0.34$ & 0.07 \\
2 & WD\,J1203$-$0351 & 83 & $91_{-3}^{+4}$ & 19.36 & DA & $0.84 \pm 0.04$ & 16.0y (G+PZ) & $14.5_{-1.3}^{+2.9}$ & $0.80_{-0.07}^{+0.09}$ & $1.35_{-0.19}^{+0.27}$ & B & $6.50 \to 1.17$ & 1.10 \\
3 & WD\,J1042$+$1231$^*$ & 362 & $329_{-14}^{+15}$ & 18.37 & DA & $0.53 \pm 0.02$ & 23.1y (G+PSZ) & $>12.5$ & $>0.74$ & $>0.96$ & B & $1.26 \to 0.46$ & 0.10 \\
4 & WD\,J0020$+$3643 & 169 & $175_{-6}^{+7}$ & 19.44 & DA & $1.03 \pm 0.03$ & 23.5y (G+PSZ) & $11.1_{-1.0}^{+1.4}$ & $0.68_{-0.09}^{+0.10}$ & $1.13_{-0.21}^{+0.27}$ & C & $3.25 \to 1.04$ & 0.04 \\
5 & WD\,J1622$-$6954$^*$ & 402 & $372_{-17}^{+19}$ & 18.95 & DA & $0.52 \pm 0.03$ & 5.1y (G) & $>8.5$ & $>0.61$ & $>0.68$ & B & $1.72 \to 0.67$ & 0.05 \\
6 & WD\,J1210$+$7102 & 128 & $134\pm2$ & 18.43 & DC & $0.50 \pm 0.03$ & 15.8y (G+PZ) & $5.9_{-0.3}^{+0.4}$ & $0.58\pm0.03$ & $0.63\pm0.05$ & C & $4.23 \to 0.42$ & 0.04 \\
7 & WD\,J1459$-$1603$^\dagger$ & 219 & $218_{-8}^{+9}$ & 18.50 & DC & $0.45 \pm 0.02$ & 16.0y (G+PZ) & $8.4_{-1.0}^{+1.1}$ & $0.55_{-0.10}^{+0.12}$ & $0.55_{-0.14}^{+0.21}$ & C & $1.36 \to 0.62$ & 0.44 \\
8 & WD\,J2102$-$0545$^*$ & 472 & $392_{-23}^{+27}$ & 18.42 & DA & $0.49 \pm 0.02$ & 25.8y (G+PSZ) & $5.3_{-0.4}^{+0.6}$ & $0.54\pm0.04$ & $0.55_{-0.05}^{+0.06}$ & C & $2.07 \to 0.54$ & 0.33 \\
9 & WD\,J0621$-$4227$^*$ & 341 & $339_{-9}^{+10}$ & 18.44 & DA & $0.55 \pm 0.03$ & 5.2y (G) & $>4.8$ & $>0.51$ & $>0.53$ & C & $1.78 \to 0.52$ & 0.06 \\
10 & WD\,J0322$-$7037$^*$ & 340 & $310\pm10$ & 18.73 & DA & $0.54 \pm 0.02$ & 5.0y (G) & $>6.5$ & $>0.50$ & $>0.52$ & C & $2.18 \to 0.64$ & 0.14 \\
11 & WD\,J2001$-$2903$^+$ & 244 & $268_{-11}^{+12}$ & 18.37 & DA & $0.49 \pm 0.02$ & 15.7y (G+PZ) & $>13.1$ & $>0.49$ & $>0.49$ & B & $1.24 \to 0.61$ & 0.10 \\
12 & WD\,J0256$-$2200 & 270 & $247\pm7$ & 18.37 & DA & $0.53 \pm 0.02$ & 15.8y (G+PZ) & $7.1_{-0.8}^{+0.7}$ & $0.49_{-0.03}^{+0.05}$ & $0.50_{-0.05}^{+0.07}$ & C & $2.69 \to 0.57$ & 0.08 \\
13 & WD\,J1213$+$3548$^\dagger$ & 117 & $124_{-5}^{+6}$ & 18.23 & DA & $0.38 \pm 0.03$ & 21.8y (G+PSZ) & $7.6_{-0.6}^{+0.7}$ & $0.49_{-0.10}^{+0.16}$ & $0.42_{-0.12}^{+0.25}$ & C & $2.53 \to 1.38$ & 1.24 \\
14 & WD\,J2105$+$1406 & 290 & $277_{-11}^{+12}$ & 18.80 & DA & $0.61 \pm 0.03$ & 15.9y (G+PZ) & $7.8_{-0.9}^{+1.5}$ & $0.48_{-0.05}^{+0.07}$ & $0.53_{-0.07}^{+0.11}$ & C & $2.30 \to 0.66$ & 0.11 \\
15 & WD\,J1152$+$2619$^+$$^\dagger$ & 134 & $141\pm4$ & 18.28 & DA & $0.44 \pm 0.02$ & 15.8y (G+PZ) & $10.3_{-1.0}^{+1.4}$ & $0.42_{-0.06}^{+0.10}$ & $0.36_{-0.08}^{+0.13}$ & C & $2.24 \to 0.85$ & 0.51 \\
16 & WD\,J1538$+$7147 & 293 & $367_{-13}^{+14}$ & 18.61 & DA & $0.44 \pm 0.02$ & 15.6y (G+PZ) & $>8.0$ & $>0.38$ & $>0.32$ & C & $1.44 \to 0.54$ & 0.07 \\
17 & WD\,J0945$-$4523$^*$$^\ddagger$ & 336 & $359\pm6$ & 16.17 & DA & $0.45 \pm 0.02$ & 5.2y (G) & $>8.2$ & $>0.33$ & $>0.27$ & C & $1.16 \to 0.24$ & 0.21 \\
18 & WD\,J0342$+$6205 & 209 & $212_{-9}^{+10}$ & 19.16 & DA & $0.44 \pm 0.02$ & 13.8y (G+PZ) & $>6.7$ & $>0.31$ & $>0.24$ & C & $2.07 \to 1.26$ & 0.11 \\
19 & WD\,J1705$-$8319 & 264 & $269_{-5}^{+6}$ & 18.10 & DA & $0.76 \pm 0.04$ & 5.1y (G) & $>5.1$ & $>0.31$ & $>0.32$ & C & $1.32 \to 0.40$ & 0.22 \\
20 & WD\,J2221$-$2327 & 207 & $230\pm5$ & 17.31 & DA & $0.52 \pm 0.02$ & 16.2y (G+PZ) & $7.1\pm0.8$ & $0.29_{-0.02}^{+0.04}$ & $0.24_{-0.02}^{+0.04}$ & C & $1.56 \to 0.31$ & 0.25 \\
21 & WD\,J2022$-$2013$^\ddagger$ & 211 & $178_{-6}^{+7}$ & 18.94 & DA & $0.40 \pm 0.03$ & 16.8y (G+PZ) & $8.8_{-1.1}^{+1.5}$ & $0.28_{-0.06}^{+0.09}$ & $0.20_{-0.05}^{+0.09}$ & C & $1.96 \to 0.67$ & 0.08 \\
22 & WD\,J0335$-$4621 & 199 & $197\pm2$ & 15.90 & DB & $0.45 \pm 0.02$ & 4.9y (G) & $>5.9$ & $>0.26$ & $>0.19$ & C & $1.17 \to 0.20$ & 0.19 \\
23 & WD\,J2043$+$0843$^+$ & 106 & $108\pm3$ & 19.61 & DC & $0.33 \pm 0.03$ & 24.9y (G+PSZ) & $8.1\pm1.5$ & $0.25_{-0.04}^{+0.05}$ & $0.15_{-0.03}^{+0.04}$ & C & $2.20 \to 1.11$ & 0.05 \\
24 & WD\,J0012$-$6650 & 145 & $151\pm2$ & 18.45 & DA/DC? & $0.49 \pm 0.03$ & 5.2y (G) & $>6.2$ & $>0.23$ & $>0.17$ & C & $1.44 \to 0.46$ & 0.04 \\
25 & WD\,J0126$+$7004 & 147 & $151\pm3$ & 18.84 & DA & $0.43 \pm 0.02$ & 15.1y (G+PZ) & $>8.0$ & $>0.18$ & $>0.12$ & C & $1.88 \to 1.07$ & 0.05 \\
26 & WD\,J0026$-$2634 & 150 & $130_{-2}^{+3}$ & 18.65 & DA & $0.42 \pm 0.03$ & 16.0y (G+PZ) & $>6.5$ & $>0.16$ & $>0.10$ & C & $1.55 \to 0.53$ & 0.03 \\
27 & WD\,J0440$-$3245$^+$ & 143 & $142\pm2$ & 18.07 & DC & $0.43 \pm 0.02$ & 5.1y (G) & $>5.5$ & $>0.11$ & $>0.07$ & C & $1.00 \to 0.42$ & 0.23 \\
28 & WD\,J2132$-$0943 & 188 & $178\pm4$ & 18.17 & DA & $0.40 \pm 0.02$ & 17.1y (G+PZ) & $>5.0$ & $>0.10$ & $>0.06$ & C & $0.98 \to 0.39$ & 0.07 \\
\hline
\end{tabular}
\end{table*}

\subsection{The nature of the companions}
\label{sec:classes}

We now come to the central question of this paper. As set out in Section~\ref{sec:light}, we first assume that every companion is dark, and ask whether any of them must be heavier than a WD. We then ask how the answer changes if a WD companion contributes light.

\begin{figure*}
\centering
\includegraphics[width=0.98\textwidth]{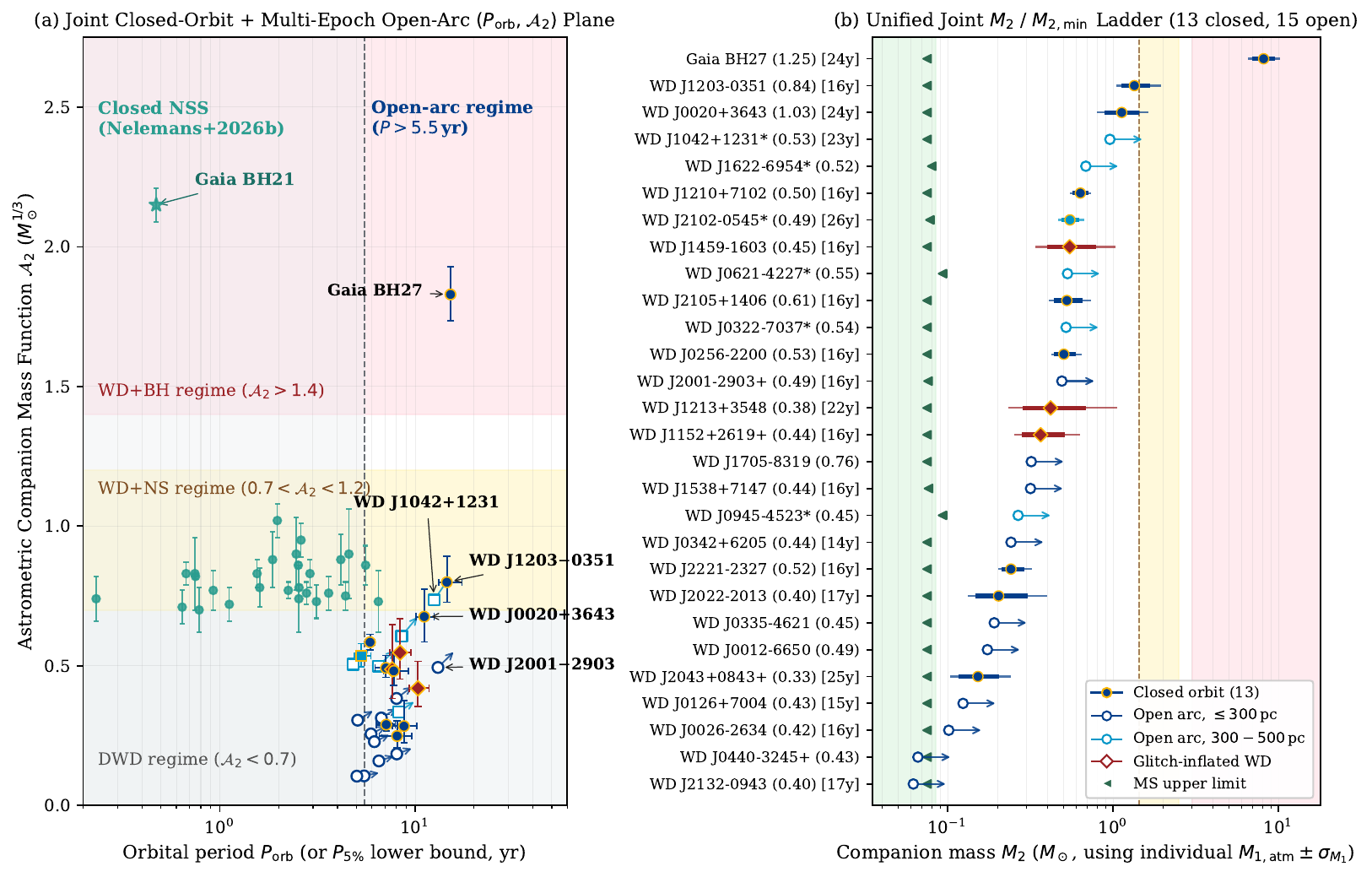}
\script{fig4_mass_ladder_500pc.py}
\caption{Companion masses across the $\porb \approx 5.5\,$yr boundary, assuming dark companions. \textit{Panel (a):} Astrometric mass function $\aast$ against orbital period for the $28$ closed-orbit systems of \citet{Nelemans2026b} (teal; the labelled star is Gaia\,BH21, \citealt{GaiaCollab2026_BH}) and the 28 wide-orbit WDs of this work: filled symbols with $68\,$per cent error bars for the 13 closed orbits, open symbols with upward arrows at the $5\,$per cent lower limits of the 15 open arcs, and dark-red diamonds for WDs affected by single-transit glitches. \textit{Panel (b):} Companion masses $M_2$ or $M_{2,\min}$ in ranked order, computed with each star's own $M_{1,{\rm atm}} \pm \sigma_{M_1}$ (in parentheses), with the archival baseline in brackets. Thick and thin bars span the 16--84 and 5--95 per cent intervals of the closed orbits. Green triangles mark the photometric limits on main-sequence companions (Section~\ref{sec:atm_results}), drawn at $0.075\msun$ where only brown dwarfs remain.}
\label{fig:ladder}
\end{figure*}

If the companions are dark, three systems exceed $\aast = 0.7$, the boundary between WD+WD and WD+NS candidates adopted by \citet{Nelemans2026b}, and three have $M_2$ (or a lower limit on it) above $1\msun$, with a fourth, WD\,J1042$+$1231, just below (Fig.~\ref{fig:ladder}). To test whether any of them requires a NS or BH, in a way that barely depends on the priors, we compare the best joint fit with the best fit restricted to $M_2 \leq 1.37\msun$, close to the maximum mass of a WD. Only Gaia\,BH27 is strongly penalised ($\Delta\chi^2 = 320$). Every other system, WD\,J1042$+$1231 included, fits almost equally well with a WD-mass companion ($\Delta\chi^2 \leq 1.7$; Appendix~\ref{app:priors}). Gaia\,BH27 is therefore the only system in which the astrometry excludes a WD companion.

The data can nevertheless favour a NS or BH without requiring one. We measure how strongly with $p_{>1.37}$, the posterior probability that a dark companion is heavier than $1.37\msun$. The prior alone gives $p_{>1.37} = 0.47$, so values near or below this do not favour a NS or BH over a WD.

To test whether a luminous WD companion could also explain the data, we searched every posterior draw for pairs of WDs, possibly of different temperatures, that reproduce $\mathcal{A}_{2,{\rm obs}}$ (equation~\ref{eq:a2_light}), the total $G$-band flux and the flux-weighted $\teff$ of the single-WD fit (Appendix~\ref{app:twowd}). As anticipated in Section~\ref{sec:light}, companion light raises both masses. The primary must be smaller, and hence more massive, to leave room for the companion's flux, and the photocentre moves less than the primary, so that a given $\mathcal{A}_{2,{\rm obs}}$ needs a larger $M_2$. Solutions with the photocentre on the companion's side of the centre of mass ($S > M_2/M_1$) occur in 13 of the 28 systems. Where they exist at the median orbit, however, they need a $0.17\text{--}0.46\msun$ companion that is nearly as bright as the primary ($S \gtrsim 0.4$). Such a companion would be a low-mass helium-core WD, which is not expected on such wide orbits \citep[][Section~\ref{sec:pop}]{Rappaport1995,Tauris1999}. A brown dwarf, on the other hand, adds almost no light in $G$, and so belongs to the dark case.

Every companion in our sample is consistent with emitting a negligible fraction of the light. We therefore sort them into three classes according to whether they must be a NS or BH:
\begin{itemize}
\item \textit{Class A: NS or BH required ($p_{>1.37} > 95\,$per cent; 1 system).} Our selection recovers the massive magnetic WD+BH binary Gaia\,BH27 \citep[WD\,J1737$+$2420;][]{ElBadry2026_BH27} without any source-specific tuning. Over $24\,$yr, the joint fit gives $\porb = 15.2 \pm 0.7\,$yr, $e = 0.12 \pm 0.02$, and $M_2 = 8.1^{+1.1}_{-0.9}\msun$ for a $1.25\msun$ primary, consistent with \citet{ElBadry2026_BH27}. Its mass function alone, $\aast^3 = M_2^3/(M_1+M_2)^2 > 4.7\msun$ (95 per cent), is a strict lower limit on $M_2$ and exceeds the mass of any NS. The companion is therefore a BH, whatever the primary mass or the companion light. No pair of WDs reproduces the data at any flux ratio, and the companion is far too massive to be an unresolved pair of WDs. At $130\,$pc, closer than Gaia\,BH21 at $\approx 200\,$pc \citep{GaiaCollab2026_BH}, it is the nearest known BH \citep[see also][]{ElBadry2026_BH27}. A systemic RV from the ground would give its 3D space velocity, and so constrain the natal kick of the BH \citep{ElBadry2026_BH27}.
\item \textit{Class B: undecided between a NS or BH and a WD ($p_{>1.37} = 40\text{--}95\,$per cent; 4 systems).} The most interesting of these is the nearby massive WD\,J1203$-$0351 ($91\,$pc). With \gaia{} data alone, its companion could be anything from a massive WD to a BH. Adding PS1 and ZTF positions closes the orbit at $\porb = 14.5^{+2.9}_{-1.3}\,$yr with a low eccentricity, and gives $M_2 = 1.35^{+0.27}_{-0.19}\msun$ for a $0.84\msun$ primary. This rules out a BH, and makes the system a possible wide-orbit analogue of the nearby massive-WD+NS candidate WDJ0600$-$2930 \citep{Nelemans2026b}. Its $p_{>1.37}$ sits at the prior value, but the companion has about a solar mass or more either way ($M_2 > 1.06\msun$ at $95\,$per cent). A massive, almost dark WD companion is about equally likely. Such a WD companion would have to contribute less than $\approx 7\,$per cent of the primary's flux, and an unresolved inner pair of WDs would have to contribute $4\text{--}40\,$per cent. If deep spectroscopy finds neither, a NS becomes the most likely explanation. Its large excess jitter comes mainly from a single outlying transit, without which the residuals show no periodic signal, but it does not drive the result: a heavy-tailed likelihood gives the same period and a nearly identical mass.

The other three class B systems are open arcs, whose ambiguity comes from the orbit itself. The strongest of these is WD\,J1042$+$1231 (GALEX\,J104216.7$+$123112, $329\,$pc). Across $23\,$yr, the joint fit requires $\porb > 12.5\,$yr and $M_2 > 0.96\msun$ (95 per cent), with $p_{>1.37} = 0.85$, the only class B value clearly above the prior. This limit rests on the archival data: it falls without ZTF, and rises without the refraction correction (Table~\ref{tab:sens}). The SDSS spectrum confirms the photometric primary mass and disfavours a near-equal double WD (Section~\ref{sec:atm_results}), although a fainter WD companion ($S \lesssim 0.14$), which the astrometry allows, would barely alter the Balmer profiles. A massive WD companion is thus disfavoured, but not excluded. For WD\,J2001$-$2903 and WD\,J1622$-$6954, $p_{>1.37}$ also lies above the prior, but less clearly.
\item \textit{Class C: WD-mass companions ($p_{>1.37} < 40\,$per cent; 23 systems).} This class contains 11 closed orbits with periods of $5\text{--}11\,$yr, all consistent with wide double WDs. Among them are the massive double WD candidate WD\,J0020$+$3643, with two WDs of about a solar mass each on an $11\,$yr orbit, and the best-constrained orbit in the sample, that of the helium-rich WD\,J1210$+$7102 at $6\,$yr. The shortest, WD\,J2102$-$0545 at $5.3^{+0.6}_{-0.4}\,$yr, closes only with the refraction-corrected archival positions (Section~\ref{sec:sys}). In most class C systems, the median orbit is reproduced by a companion with less than $1\,$per cent of the light, as an old, cool WD would give. All 23 also have solutions with two luminous, and then more massive, WDs. Membership of class C does not exclude a NS either: ten of these systems retain a probability of at least $5\,$per cent that $M_2 > 1.37\msun$, and the masses from open arcs are lower limits.
\end{itemize}
The boundary between classes B and C is arbitrary, but any threshold between $30$ and $45\,$per cent gives the same classes. Without the refraction correction, WD\,J0342$+$6205, an extremely-low-mass WD candidate of \citet{PelisoliVos2019}, would move into class B.

For class C, the effect of companion light is large. Even in WD\,J1210$+$7102, the best-constrained system, a companion contributing a fifth of the primary's light would nearly double $M_2$, far more than its formal error. For the four systems we tested (Fig.~\ref{fig:twowd}), the photometry and XP spectra cannot tell one WD from two: a second WD improves the fit only marginally once the astrometry is imposed, and substantial flux ratios remain acceptable in all four.

\subsection{Comparison with the closed DR4 orbits}
\label{sec:diag}

\begin{figure*}
\centering
\includegraphics[width=0.98\textwidth]{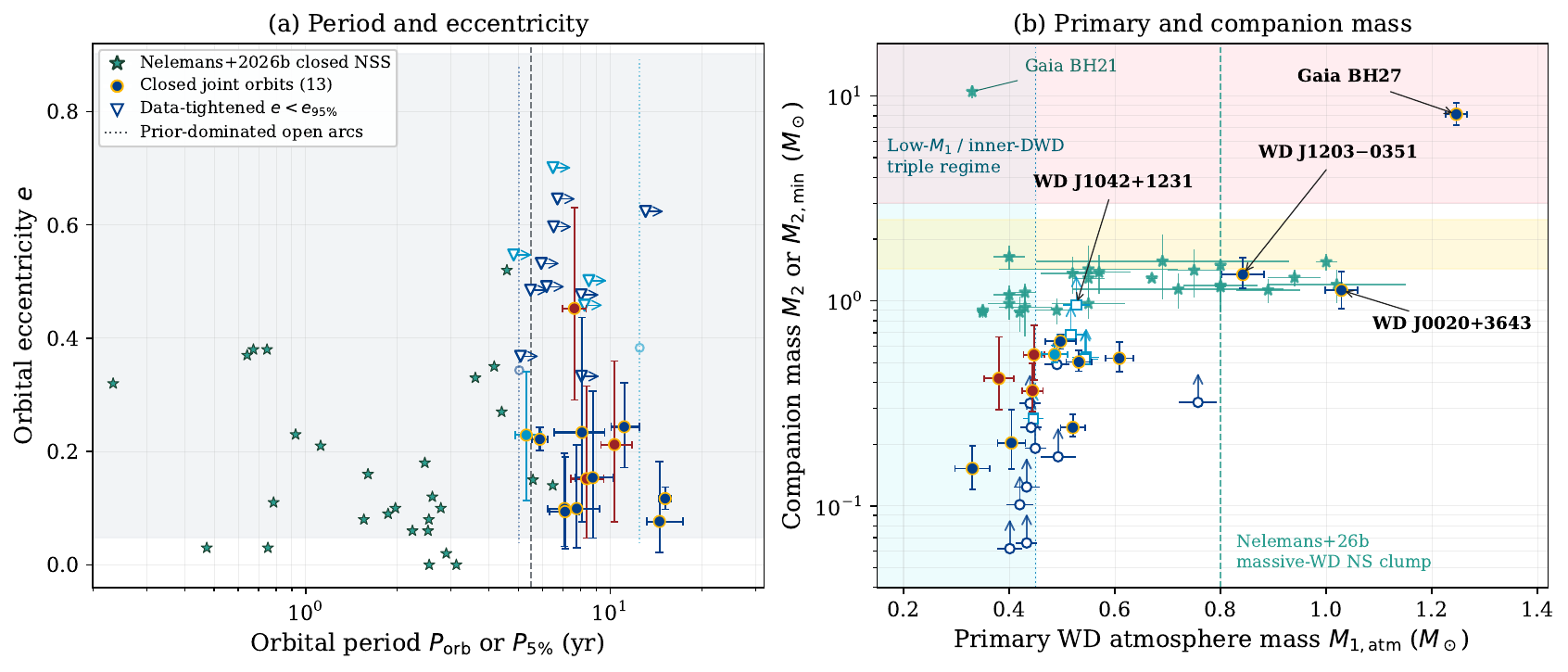}
\script{fig5_joint_diagnostics_500pc.py}
\caption{Comparison of the 28 wide-orbit WDs of this work with the $28$ closed-orbit WD+NS/BH systems of \citet{Nelemans2026b}. \textit{(a)} Period against eccentricity, with the 13 closed orbits at $e = 0.08\text{--}0.45$. Open symbols mark the open arcs, whose eccentricities are largely set by the prior. \textit{(b)} $M_1$ against $M_2$, separating massive primaries ($M_1 > 0.8\msun$) with NS or BH companions from low-mass primaries ($M_1 < 0.45\msun$), whose light may be blended with that of a second WD. The labelled teal star is Gaia\,BH21 \citep{GaiaCollab2026_BH}. The masses assume a dark companion.}
\label{fig:diag}
\end{figure*}

Finally, we compare our wide binaries with the closed DR4 orbits of \citet{Nelemans2026b} (Figs~\ref{fig:diag} and~\ref{fig:wddist}). Three differences stand out, and we ask how far each comes from the different selections.

The first concerns the eccentricities (Fig.~\ref{fig:diag}a). Roughly half of the closed DR4 orbits show significant eccentricity, with values up to $e \approx 0.52$. By contrast, the 12 well-constrained wide orbits in our sample all have modest eccentricities ($e \lesssim 0.25$). Our \textsc{ruwe} selection, however, disfavours eccentric orbits (Section~\ref{sec:pop}).

The second concerns temperatures and distances. Cool WDs drop below the detection horizon near $300\,$pc (Section~\ref{sec:sensitivity}), so every dynamical WD beyond this distance is hot or of lower mass. This effect pulls the median primary mass of our sample down to $0.49\msun$.

The third concerns the masses themselves (Fig.~\ref{fig:diag}b). Among massive primaries, WD\,J1203$-$0351 falls within the clump of massive WDs with NS companions found by \citet{Nelemans2026b}, the double WD candidate WD\,J0020$+$3643 lies just below it, and Gaia\,BH27 lies well above. This hints, from three systems, that the population with massive primaries extends to periods of a decade. At the low-mass end, nearly half of our primaries appear to have masses at or below $0.45\msun$. Six of them lie between $0.435$ and $0.45\msun$, but this grouping is probably an artefact of our interpolation between the helium-core and carbon--oxygen tracks (Section~\ref{sec:atm}). Canonical single-star evolution cannot produce WDs below $0.45\msun$ within a Hubble time, so most low-mass WDs are thought to be helium-core WDs stripped by binary mass transfer \citep{Marsh1995,Tauris1999,Brown2011}, although enhanced red-giant mass loss in metal-rich single stars has been proposed to form a minority of field low-mass WDs \citep{Kilic2007}. Alternatively, the apparently low masses may reflect the combined light of two carbon--oxygen WDs \citep{Nelemans2026a}. Correcting for this would move a system up and to the right in Fig.~\ref{fig:diag}b (Section~\ref{sec:pop}).

\section{Discussion}
\label{sec:discussion}

\subsection{The binary population}
\label{sec:pop}

Together with the closed DR4 orbits, our sample shows that detached WD binaries with unseen compact companions continue well beyond the $5.5\,$yr DR4 baseline (Fig.~\ref{fig:ladder}a). Neither sample is corrected for completeness, so this shows that such systems exist, not how common they are. Since our cuts favour purity over completeness (Section~\ref{sec:funnel}), the Galaxy probably holds many more of them than we find. Population synthesis has predicted the numbers of such systems mainly for main-sequence companions \citep{Breivik2017_BH}. The number of WD+BH binaries for each star+BH binary, however, depends strongly on the mass-ratio distribution and the age of the population \citep{Rowan2026}, which a census such as this can eventually test.

The companion masses of the two samples cannot be compared directly. The WD+NS and WD+BH candidates of \citet{Nelemans2026b} all lie above $\aast = 0.7$, which requires companions of about a solar mass or more. Beyond the baseline, by contrast, a given companion moves the WD farther, so we reach companions of only $0.1\text{--}0.3\msun$ (Fig.~\ref{fig:sens}a). Our three systems above $\aast = 0.7$ fall within the range of their sample, which also contains one BH. The lower masses found here thus reflect the selection, not a different population.

Most of our companions have WD masses: 23 of the 28, including 11 of the 13 closed orbits, and no open arc requires a heavier companion. Massive WDs are likewise rare among the WD companions of K and M dwarfs at separations of $\approx 1\,$au \citep{Hallakoun2024}. The closed double WD candidates have modest eccentricities ($e \lesssim 0.25$). These are comparable to those of the WD companions of main-sequence stars at shorter periods \citep{Yamaguchi2024}, and to the low-eccentricity end of post-mass-transfer binaries at $10^3\text{--}10^4\,$d. Our selection, however, favours low eccentricities. An eccentric orbit spends most of its time near apastron, where the curvature of its path over $5.5\,$yr is weakest.

Why, then, are the masses of class C so low? Nearly half of the primaries appear to have masses at or below $0.45\msun$ (Section~\ref{sec:diag}), and the four lowest-mass closed orbits need companions of only $0.1\text{--}0.4\msun$. If the companions are dark, both stars must be helium-core WDs: the primaries because of their masses, and the companions because the photometry excludes M dwarfs and the dynamical limits exclude brown dwarfs in all but two systems (Section~\ref{sec:atm_results}). Yet mass transfer that strips a red giant on an orbit of several years leaves a core of nearly half a solar mass \citep{Rappaport1995,Tauris1999}. Two ordinary carbon--oxygen WDs that both shine would explain both low masses more naturally (dashed curve in Fig.~\ref{fig:cmd}b), because their combined light lowers the inferred $M_1$ and shrinks the orbit of the photocentre (Section~\ref{sec:light}). A pair of typical $0.6\msun$ WDs would have $\aast \approx 0.5\msun^{1/3}$ if the companion were dark. A companion with a tenth to a third of the primary's light brings this down to the values of our four lowest-mass closed orbits.

Companion light would also remove most of the difference from \citet{Nelemans2026b}, whose boundary at $\aast = 0.7$ selects against luminous companions. If each class C companion contributed a tenth of the primary's light, about half of our low-mass primaries would move into the range of ordinary carbon--oxygen WDs, removing most of the difference in $M_1$ between the two samples. The light could also come from a tight inner pair in a hierarchical triple. As the Balmer-line fit to WD\,J1042$+$1231 shows (Section~\ref{sec:atm_results}), a single good spectrum can begin to tell these cases apart. Until such spectra are available, the class C masses are best regarded as lower limits with respect to companion light.

\subsection{Lessons for searches based on open arcs}
\label{sec:sys}

Other searches for wide companions in \gaia{} DR4 epoch astrometry are likely to meet the same problems as ours. We see four lessons.

\textit{Companion masses from $5.5\,$yr \gaia{}-only arcs are set largely by the prior.} An open arc measures mainly the curvature of the star's path on the sky, that is, its acceleration. This curvature scales as $a_0/\porb^2$, so a small orbit with a short period and a large orbit with a long period can produce the same arc, and the data alone cannot tell them apart. Since the companion mass grows with the size of the orbit, the inferred mass then depends on how the prior weighs small against large orbits. As explained in Section~\ref{sec:mcmc}, a zero-mean Gaussian prior on the Thiele--Innes elements, whose width scales as $\porb^{2/3}$, is convenient because it keeps the fit linear, but it weighs orbits by $a_0^3 \sin^2 i$ and so strongly favours large, edge-on orbits. In fits to the \gaia{} data alone, it raises the lower limits on $M_2$ by a median factor of seven relative to our priors (Table~\ref{tab:sens}). For WD\,J1203$-$0351, it would wrongly suggest a BH. The archival positions remove most of this bias: in the joint fits, the same prior raises the lower limits by a median factor of only $1.2$. Even so, it would move ten of the 23 class C systems into class B, including all seven without archival data. The bias itself is known \citep{Hobbs2026}, as are its effect on model comparison \citep{Baycroft2026} and the influence of any prior when the data cover only a small part of the orbit \citep{Lucy2014,ONeil2019}. Here we quantify it for DR4 open arcs of WDs. With our priors, the \gaia{}-only posteriors are broad but not misleading: in all but one of the 20 systems with archival data, the joint mass lies within the $90\,$per cent interval of the \gaia{}-only fit. We therefore recommend that claims of NS or BH companions from short DR4 arcs state the prior they imply for $a_0$ and $\cos i$, and quote the $\Delta\chi^2$ relative to the best solution with a WD-mass companion.

\textit{Archival astrometry is powerful, but has its own weaknesses.} Archival positions close 13 of the 20 orbits they cover (Section~\ref{sec:dyn_sample}). They even close the $5.3\,$yr orbit of WD\,J2102$-$0545. That DR4 lists no orbit for it is not surprising, since its period exceeds the $5.1\,$yr spanned by its transits, the \gaia{} data alone allow $4.8\text{--}15.5\,$yr, and its orbit is small ($a_0 \approx 4\,$mas, against $6\text{--}17\,$mas for DR4 catalogue orbits longer than $4\,$yr). Archival astrometry does, however, have three weaknesses. First, the annual bins are few and far less precise than \gaia{} transits, so a handful of discrepant positions can move an orbit; six of the 13 closed orbits close only with ZTF (Section~\ref{sec:dyn_sample}). Second, any difference between the WD and its reference stars leaks into the orbit. Refraction is the largest such effect, and without the correction (Section~\ref{sec:mcmc}) two orbits no longer close. Third, the ground-based data stop at $\delta \approx -30^\circ$. Results from open arcs therefore carry a systematic uncertainty from the archival data.

\textit{Single transits can matter.} One outlying transit can mimic the excess scatter caused by orbital motion, and same-spin transit pairs offer a simple check (Section~\ref{sec:blend}). In three of our four high-jitter systems, a heavy-tailed likelihood changes $M_2$ by less than its uncertainty, but it halves the median mass of WD\,J1213$+$3548 (Table~\ref{tab:sens}).

\textit{\gaia{} DR5 will help.} By extending \gaia{}'s own baseline to $\approx 10.5\,$yr, DR5 will raise its sensitivity to orbital curvature by nearly a factor of four. It should close many of the \gaia{}-only systems, WD\,J1622$-$6954 among them, and, combined with PS1 and ZTF, sharply reduce the prior dependence of the longest arcs. It should thus decide the nature of the three open arcs in class B. DR5 will, in turn, open up the regime beyond its own baseline. Its larger samples may also allow a machine-learning classifier to replace the fixed thresholds used throughout our analysis.

\subsection{Follow-up}
\label{sec:followup}

In most cases, astrometry alone cannot tell a NS from a faint WD. Spectroscopy can help in two ways. First, a single good spectrum can settle many class C systems: a second set of lines, or a spectroscopic $\logg$ above the photometric one, reveals a second WD \citep{Nelemans2026a}. Since RVs follow the primary, whereas the astrometry follows the photocentre, an RV amplitude larger than the astrometric orbit predicts also betrays companion light. For class B, the same observations limit the light of a WD companion. This is most urgent for WD\,J1203$-$0351, where such a companion must be nearly dark. Second, RVs can measure the orbit itself, but this is harder. For a $15\text{--}25\,$yr orbit around a NS or BH, the RV semi-amplitude of the WD is only $\approx 10\text{--}20\,\mathrm{km\,s}^{-1}$ and changes by a few $\mathrm{km\,s}^{-1}$ per year at most, and the candidates are faint (median $G \approx 18.4$).

Of the 28 WDs, 21, including all four in class B, are best fitted as DA stars. Their narrow non-LTE H$\alpha$ cores allow RV precisions of a few $\mathrm{km\,s}^{-1}$ with medium- or high-resolution spectrographs \citep{Napiwotzki2020,Munday2025}, and their Balmer lines give $\logg$ from a single spectrum. The other seven, Gaia\,BH27 among them, lack sharp Balmer cores. Together with the closed-orbit candidates of \citet{Nelemans2026b}, about $80$ candidate WD binaries with unseen companions are now known, and \gaia{} DR5 will add more. Monitoring tens to hundreds of targets at $G \approx 18\text{--}20$ for several years is expensive with conventionally allocated time on $8\,$m telescopes. It is better suited to dedicated time-domain spectroscopic facilities, such as the proposed ESO Time Domain Telescope \citep[TDT;][]{Groot2026_TDT}, and to multi-object spectroscopic surveys such as 4MOST \citep{deJong2019_4MOST} and DESI \citep{DESICollab2025_DR1}.

\section{Conclusions}
\label{sec:conclusions}

We have searched for unseen compact companions to WDs within $500\,$pc that have no DR4 catalogue orbit, fitting \gaia{} DR4 epoch astrometry jointly with archival SDSS, Pan-STARRS1 and ZTF positions. Our main results are as follows.
\begin{itemize}
\item Of $48$ isolated WDs with excess astrometric scatter and photometry consistent with a single WD, 28 show orbital motion caused by an unseen companion. The photometry excludes main-sequence companions in all of them, but not a second WD.
\item The archival positions close 13 of the 20 orbits they cover, at periods of $5\text{--}15\,$yr, whereas none closes with \gaia{} data alone. This is the first systematic sample of \gaia{} astrometric WD orbits with periods of about a decade. It shows that WD binaries with unseen companions continue well beyond the DR4 baseline. The 12 well-constrained orbits all have modest eccentricities ($e \lesssim 0.25$).
\item Only Gaia\,BH27 requires a BH. At $130\,$pc, its $8.1^{+1.1}_{-0.9}\msun$ companion to a massive magnetic WD is the nearest known BH \citep[see also][]{ElBadry2026_BH27}, and neither companion light nor an unresolved double WD can explain it away.
\item Four companions could be either a NS or BH, or a WD. The nearby massive WD\,J1203$-$0351 ($91\,$pc) has a companion of $1.35^{+0.27}_{-0.19}\msun$, which is either a NS or a massive, nearly dark WD. The open arc WD\,J1042$+$1231 ($329\,$pc) has $M_2 > 0.96\msun$ at $95\,$per cent confidence for our priors.
\item The other 23 companions have WD masses, and most of these systems are probably wide double WDs. Their masses are lower limits with respect to companion light.
\item For open arcs, the prior largely sets the companion mass. With \gaia{} data alone, a Gaussian prior on the Thiele--Innes elements, which favours large, edge-on orbits \citep{Hobbs2026}, raises the lower mass limits by a median factor of seven compared with randomly oriented orbits and log-uniform priors on mass and period. Many companions that could be WDs would then appear to require a NS or BH. Archival astrometry, corrected for refraction, removes most of this effect.
\end{itemize}
Spectroscopy can now test whether any companion contributes light: a luminous WD companion would show a second set of lines, a Balmer $\logg$ above the photometric one, or an RV amplitude larger than the astrometric orbit predicts. The most urgent target is WD\,J1203$-$0351, where a WD companion would have to be nearly dark. \gaia{} DR5, with nearly twice the DR4 baseline, will then close many of the open arcs, and show whether WD\,J1042$+$1231, WD\,J2001$-$2903 and WD\,J1622$-$6954 have NS or WD companions.

\section*{A note on generative AI use}
This paper was made with two generative AI agents, \textit{Antigravity} (Google Gemini~4 Neon) and \textit{Claude Code} (Anthropic Claude Opus~5 and~5.5), from 8 December 2026. Working with access to a terminal, they retrieved the data, wrote and ran all of the analysis code, made the figures and drafted most of the text. S.S.\ chose the questions, directed the analysis and decided which results to accept. The agents also shaped the method. S.S.\ did not know the approach of \citet{ElBadry2026_BH27} when the analysis began: asked to constrain an orbit with later astrometry, the agents proposed ground-based positions tied locally to the DR4 frame, and S.S.\ then proposed fitting them jointly with the \gaia{} data. The log does not show whether the agents drew on that paper. Nor did S.S.\ know that the selection would recover Gaia\,BH27 until it appeared among the candidates. The agents made errors, some of which changed the conclusions before submission. For the sessions that changed the work, a public log of the collaboration records every instruction, error and decision taken after seeing the data (\url{https://doi.org/10.5281/zenodo.25496695}). The agents also revised the text and ran analyses in response to prompts from the authors. All authors have read the paper and take full responsibility for its content.

We (the human authors) publish this paper because we find its results interesting and informative, and because we understand how they were obtained. We also publish it to open a discussion on how such work should or should not be done. Agents such as these can now produce an analysis faster than humans can check it. In our view, the aim of science is to understand the Universe, not only to find new things in it, and what matters is human understanding. AI agents are also getting better at asking questions and judging answers, so the human role could shrink. What remains for us is to pick out, from a growing flood of technically sound results, those that matter most and that humans want and can understand. Authorship raises a second question. By any usual measure of contribution, the AI agents would head the author list of this paper, yet journals do not accept them as authors. Last, and perhaps most important, is the next generation. Some early-career researchers are already feeling, with reason, powerless against experienced researchers who use these tools. Scientific judgement is built by doing, and eventually understanding, the very tasks we now hand to agents. We must find ways for early-career researchers to still develop it, and this is where we think the real discussion on AI in science should start.

\section*{Acknowledgements}
In accordance with journal policy, we disclose that data retrieval, statistical modelling, figure generation, and initial manuscript drafting were carried out in close collaboration with \textit{Antigravity} (\textit{Google Gemini 4 Neon}) and \textit{Claude Opus} (Anthropic), as detailed in the preceding section. S.S.\ acknowledges STFC funding ST/X001075/1. We thank Poshak Gandhi and Gijs Nelemans for useful feedback during the rapid development of this paper. This work has made use of data from the European Space Agency (ESA) mission \gaia{} (\url{https://www.cosmos.esa.int/gaia}), processed by the \gaia{} Data Processing and Analysis Consortium (DPAC). We acknowledge use of the Pan-STARRS1, ZTF (IRSA), SDSS, DESI DR1, GALEX, SkyMapper, DES, VISTA VHS, 2MASS, and CatWISE2020/unWISE public archives, and the Montreal White Dwarf Database cooling grids and University of Warwick white dwarf model atmosphere grids (P.-E.\ Tremblay).

\section*{Data Availability}
All \gaia{} DR4 epoch astrometry, XP spectra, Pan-STARRS1, ZTF, SDSS, DESI DR1, and multi-band photometric archives analysed in this work are publicly available via the ESA \gaia{} Archive, MAST, IRSA, NOIRLab, and VizieR. The analysis pipeline, machine-readable tables, joint orbit posterior summaries for the $28$ dynamical WDs, and the public AI-collaboration provenance log are publicly available at \url{https://github.com/frozensimo/gaia-dr4-wide-dark-wds-public} and archived on Zenodo (\url{https://doi.org/10.5281/zenodo.25496695}).

\bibliographystyle{mnras}
\bibliography{bib}

\appendix

\section{Sensitivity of the selection to wide orbits}
\label{app:sensitivity}

Here we derive the sensitivity curves of Fig.~\ref{fig:sens}(a) and the distance horizons of Fig.~\ref{fig:sens}(b), step by step.

\textit{Step 1: Orbital wobble size.} Consider a visible WD of mass $M_1$ orbiting an unseen dark companion of mass $M_2$ on a circular orbit of period $\porb$ (in years) at distance $d$ (in kpc). By Kepler's third law, the total binary separation in astronomical units is $a_{\rm tot} = (M_1 + M_2)^{1/3} \porb^{2/3}$, and the visible WD's offset from the centre of mass is $a_1 = [M_2 / (M_1 + M_2)]\,a_{\rm tot} = \aast \porb^{2/3}$, where $\aast \equiv M_2 / (M_1 + M_2)^{2/3}$. Dividing by the distance $d$ yields the angular photocentric semi-major axis on the sky in milliarcseconds, $a_0 = a_1 / d = \aast \porb^{2/3} / d$.

\textit{Step 2: How much wobble survives \gaia{}'s linear five-parameter fit?} Over an observing baseline $T = 5.5\,$yr, a single-star \gaia{} solution fits a constant reference position and a constant linear proper motion across time $t \in [-T/2, +T/2]$. When $\porb \gg T$, the binary sweeps through only a short curved arc; the single-star fit absorbs the mean offset and average velocity along that arc, leaving behind only the nonlinear bending (curvature) of the trajectory. Projecting a circular orbit $\cos(2\pi t/\porb + \phi)$ onto \gaia{}'s 1D scan direction, subtracting its best-fitting straight line (mean and linear slope over $[-T/2, +T/2]$), and averaging over orbital phase $\phi$, scan angle, and random orbital orientation gives the unabsorbed astrometric variance
\begin{equation}
\sigma_{\rm orb}^2 = a_0^2\,f_{\rm arc}^2\!\left(\frac{\porb}{T}\right),
\end{equation}
where the dimensionless variance-retention factor is
\begin{equation}
f_{\rm arc}^2(x) = \frac{1}{3}\left[1 - \operatorname{sinc}^2\!\left(\frac{1}{x}\right) - 3\left(\frac{\cos(\pi/x)}{\pi/x} - \frac{\sin(\pi/x)}{(\pi/x)^2}\right)^2\right]
\end{equation}
with $x \equiv \porb / T$ and $\operatorname{sinc}(u) \equiv \sin(\pi u)/(\pi u)$. Intuitively, the $1$ represents the full orbital variance, $\operatorname{sinc}^2(1/x)$ is the fraction absorbed by the mean position, and the final squared bracket is the fraction absorbed by the linear proper-motion slope. For short orbits ($x \ll 1$), little motion is absorbed and $f_{\rm arc} \to 1/\sqrt{3}$ (a face-on orbit would give $1/\sqrt{2}$, and inclined orbits project to smaller amplitudes); for long open arcs ($x \gg 1$), Taylor expansion leaves only the quadratic sagitta of the arc, $f_{\rm arc}(x) \approx \pi^2 / (3\sqrt{15}\,x^2) \propto (T/\porb)^2$. Combining this with $a_0 \propto \aast \porb^{2/3} d^{-1}$ gives the open-arc scaling
\begin{equation}
\sigma_{\rm orb} \propto a_0\,x^{-2} \propto \frac{\aast}{d}\,\porb^{-4/3}\,T^2.
\label{eq:sigorb}
\end{equation}

\textit{Step 3: Translating $\sigma_{\rm orb}$ into $\textsc{ruwe} > 1.25$.} Because \textsc{ruwe} measures the ratio of the observed residual rms to the expected per-CCD uncertainty $\sigma_{\rm eff}(G)$, adding an unmodelled orbital rms $\sigma_{\rm orb}$ in quadrature inflates $\textsc{ruwe} \approx \sqrt{1 + (\sigma_{\rm orb}/\sigma_{\rm eff})^2}$. Exceeding $\textsc{ruwe} > 1.25$ therefore requires $\sigma_{\rm orb} \ge \sqrt{1.25^2 - 1}\,\sigma_{\rm eff}(G) = 0.75\,\sigma_{\rm eff}(G)$, where $\sigma_{\rm eff}(G)$ is the effective per-CCD noise level implied by the published \textsc{ruwe} values. We calibrate it empirically on eight of the dynamical WDs through $\sigma_{\rm eff} = \mathrm{rms}_{\rm 5p}/\sqrt{\textsc{ruwe}^2 - 1}$, and find that it rises from $\approx 0.4\,$mas at $G = 16$ to $\approx 1.2\,$mas at $G = 18$ and $\approx 3.3\,$mas at $G = 19.5$. Solving equation~(\ref{eq:sigorb}) for $\aast$ (and inverting equation~\ref{eq:a2} for $M_2$) produces the minimum detectable mass curves in Fig.~\ref{fig:sens}(a) and the maximum detection distance $d_{\max}(\porb)$ in Fig.~\ref{fig:sens}(b).

\textit{Step 4: Why distant detections favour hot, low-mass WDs.} For a WD of radius $R_1(M_1)$ and effective temperature $\teff$, the optical luminosity scales with surface area and Planck brightness as $L_G \propto R_1^2\,B_G(\teff)$. At a fixed apparent magnitude, the maximum accessible distance scales as $d_{\rm hor} \propto \sqrt{L_G} \propto R_1(M_1)\,\sqrt{B_G(\teff)}$. Because degenerate white dwarfs shrink as they get heavier (in the cooling tracks, $R_1$ falls roughly as $M_1^{-0.6}$ to $M_1^{-1}$ between $0.4$ and $0.8\msun$, and more steeply above), a low-mass $0.4\msun$ WD, which has a helium core ($R_1 \approx 0.020\rsun$ at $16\,000\,$K; \citealt{Althaus2013}), is $\approx 2.5$ times farther away at the same apparent magnitude than a $1.0\msun$ WD ($R_1 \approx 0.0081\rsun$) of the same temperature, over a volume about $15$ times larger ($V \propto d_{\rm hor}^3 \propto R_1^3$). This geometric bias explains why the $300\text{--}500\,$pc detections are exclusively hot ($\teff \gtrsim 14\,000\,$K; Fig.~\ref{fig:wddist}b).

\section{Supplementary tables and figures}
\label{app:atlas}

\begin{figure*}
\centering
\includegraphics[width=0.96\textwidth]{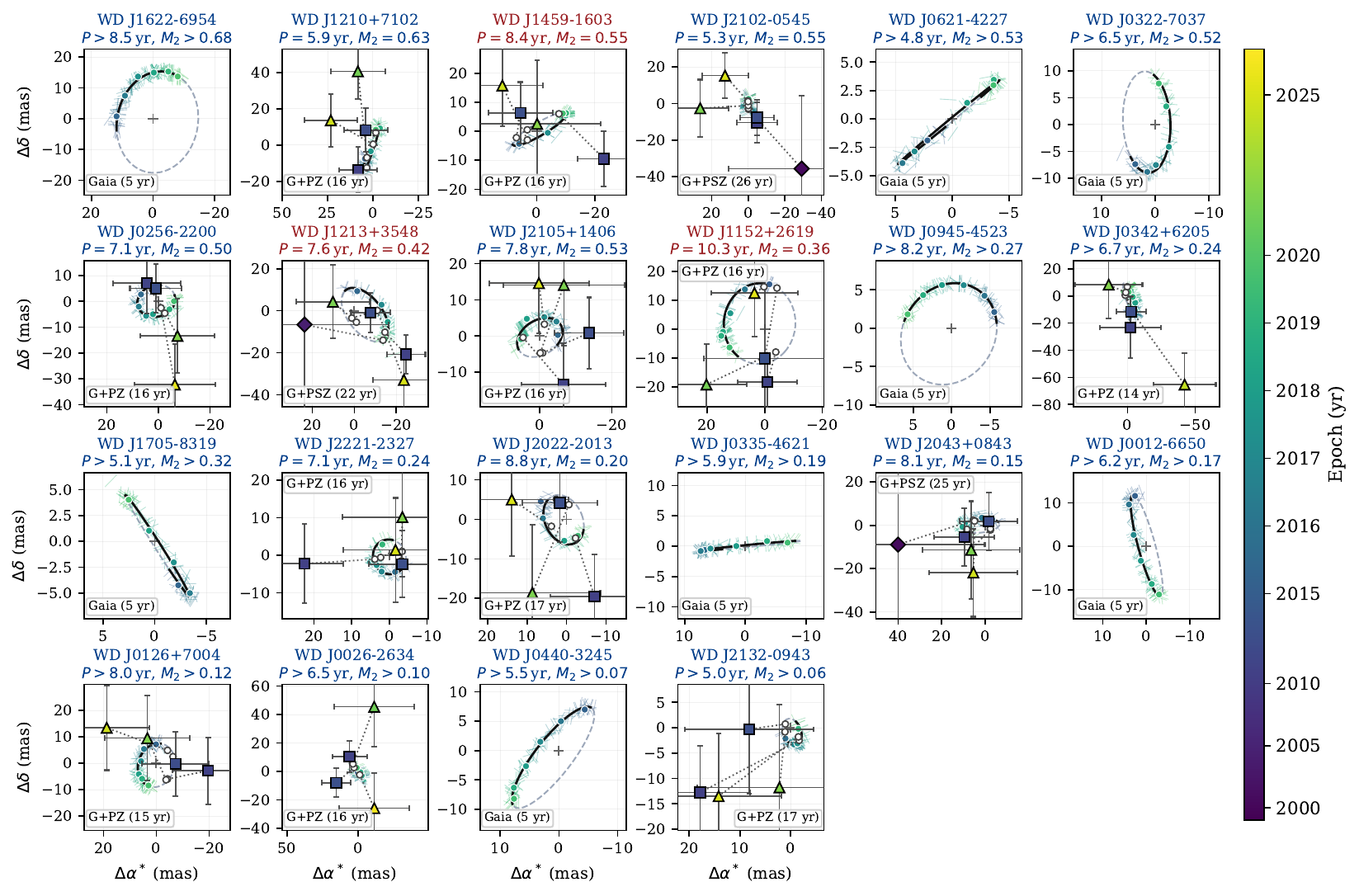}
\script{figA1_orbit_atlas_500pc.py}
\caption{Sky orbits of the remaining $22$ dynamical WDs, with the symbols of Fig.~\ref{fig:flagship}. Titles give the period and companion mass (median, or $5\,$per cent lower limit for open arcs), and the boxes the data used and their time span. Dark-red titles mark the three WDs affected by single-transit glitches.}
\label{fig:orbit_atlas}
\end{figure*}

\begin{figure*}
\centering
\includegraphics[width=0.96\textwidth]{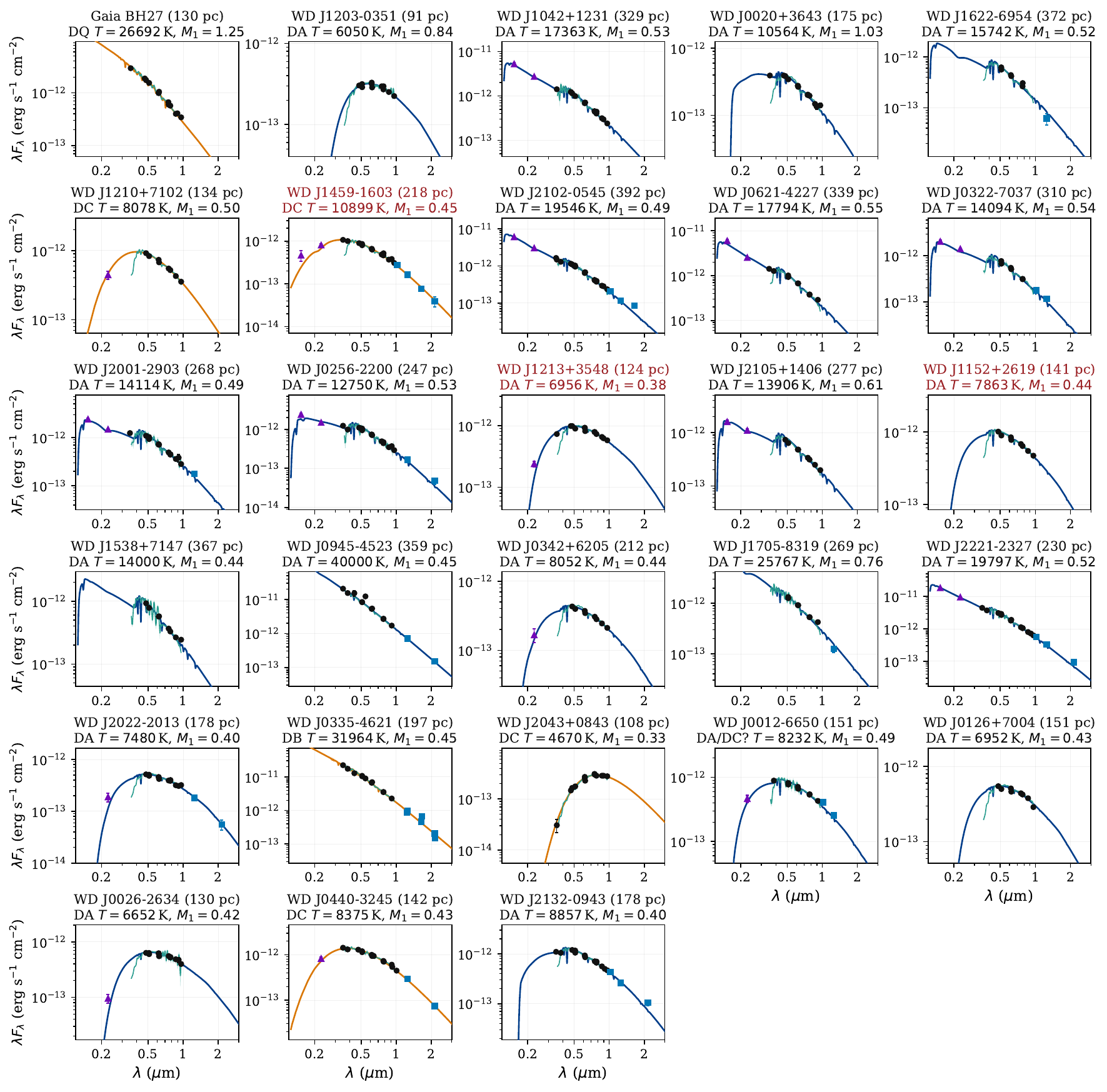}
\script{figA2_sed_atlas_500pc.py}
\caption{Multi-band UV-to-near-IR SEDs and \gaia{} XP spectra for all 28 dynamical WDs ordered by $\aast$ (Table~\ref{tab:dyn}). Purple triangles: GALEX UV; black circles: \gaia{}/SDSS/PS1/SkyMapper/DES/APASS optical; blue squares: VISTA VHS/2MASS near-IR. WISE photometry is neither fitted (Section~\ref{sec:atm}) nor shown because its $6\,$arcsec beam is prone to confusion. Twelve of the 19 WISE-detected targets show a $W1$ excess, whereas CatWISE2020 source counts predict about seven chance alignments (roughly half), with the two strongest excesses in WD\,J0126$+$7004 and WD\,J2132$-$0943 where late-L dwarfs remain allowed, and none in WD\,J0335$-$4621 (BPS\,CS\,29505$-$0015), agreeing with \citet{Xu2020}. Any cool-dwarf or debris-disc light contributes at most a few per cent in $G$, and would lower the inferred $M_2$ rather than raise it. Solid curves show the best-fitting 3D-dust-reddened Warwick DA (\citealt{Tremblay2009,Tremblay2013,Tremblay2015}; blue) and He-rich DB/DBA/DC (\citealt{Cukanovaite2021}; amber) atmospheres at the orbital distance $d_{\rm orb}$. The teal curve and band show the calibrated \gaia{} DR4 XP spectrum and its $1\sigma$ uncertainty in the same units, without rescaling.}
\label{fig:sed_atlas}
\end{figure*}

\begin{figure*}
\centering
\includegraphics[width=0.72\textwidth]{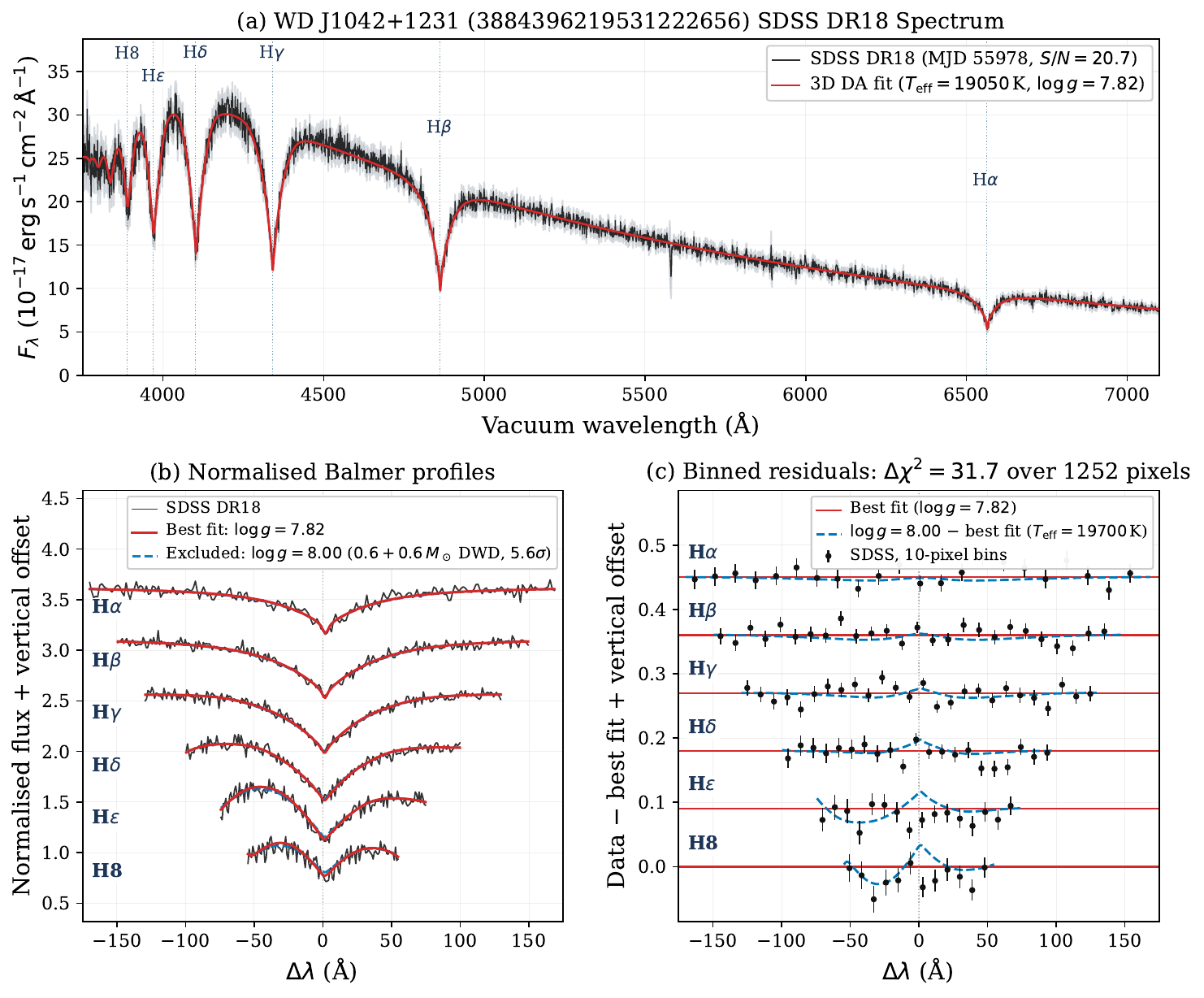}
\script{figA6_sdss_balmer_3884.py}
\caption{Archival SDSS DR18 spectroscopy of the open-arc system WD\,J1042$+$1231 (\texttt{3884396219531222656}, MJD~$55978$, $S/N = 20.7$). \textit{Panel (a):} Full optical spectrum (black, $\pm 1\sigma$ grey band) overlaid with the reddened $\langle$3D$\rangle$ DA spectrum of \citet{Tremblay2013,Tremblay2015} at the best fit of the line-profile test below ($\teff = 19\,050\,$K, $\logg = 7.82$, $E(B-V) = 0.018$, solid red). \textit{Panel (b):} Stacked continuum-normalised Balmer line profiles (H$\alpha$ through H$8$) comparing the SDSS data (black) against this single-WD model ($M_{1,{\rm spec}} = 0.54\msun$, $d_{\rm spec} \approx 360\,$pc, solid red) and a higher-gravity $\logg = 8.00$ model corresponding to an overluminous equal-mass $0.6+0.6\msun$ inner double WD (dashed blue). The two models differ by a few per cent of the continuum, below the per-pixel noise, so they are indistinguishable by eye. \textit{Panel (c):} Binned residuals of the data from the best fit (black), against the offset predicted by the $\logg = 8.00$ model with $\teff$ refitted (dashed blue). Summed over all pixels, the higher-gravity model is disfavoured at $5.6\sigma$ (statistical only). Omitting any single line still leaves $\geq 4.0\sigma$.}
\label{fig:sdss_balmer}
\end{figure*}

\begin{figure*}
\centering
\includegraphics[width=0.98\textwidth]{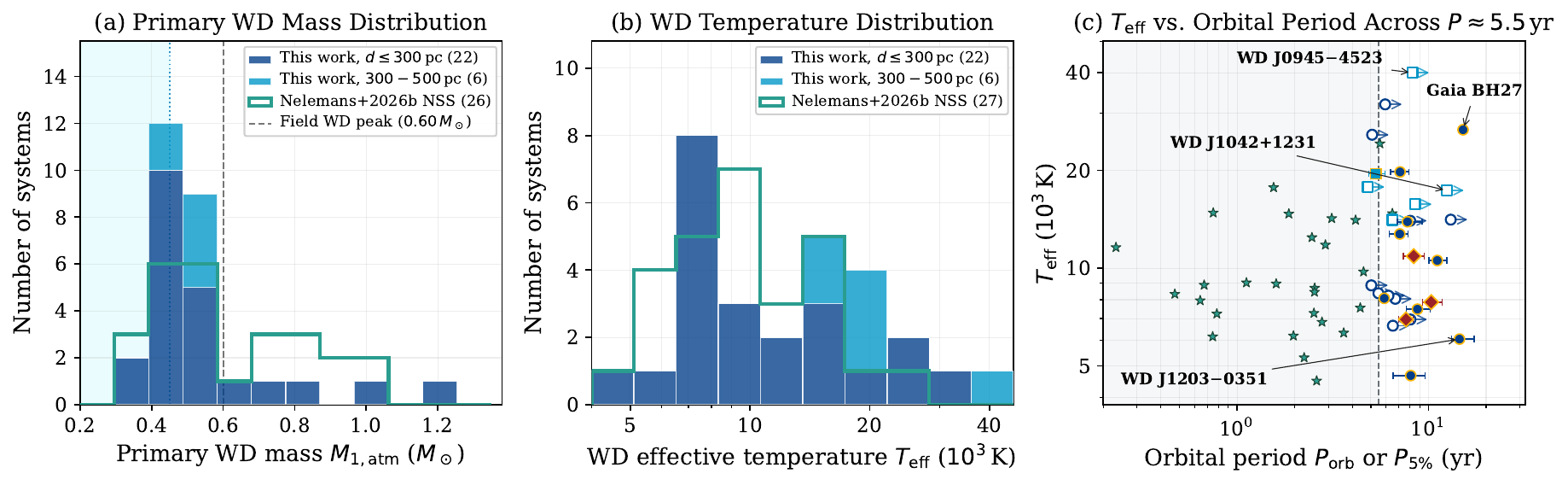}
\script{fig6_wd_distributions_500pc.py}
\caption{Primary WD physical distributions across the wide-orbit sample of this work and \citet{Nelemans2026b}. \textit{(a)} Stacked $M_{1,{\rm atm}}$ histogram for the 28 dynamical WDs ($d \leq 300\,$pc in dark blue; $300\text{--}500\,$pc in cyan) versus \citet{Nelemans2026b} (teal step) and the canonical $0.60\msun$ field WD peak (dashed). \textit{(b)} Log-spaced $\teff$ distribution showing broadly similar distributions within $300\,$pc (KS $p = 0.32$ when both samples are restricted to $d \leq 300\,$pc) and the magnitude-selected hot tail in $300\text{--}500\,$pc. \textit{(c)} Joint $\teff$ versus $\porb$ (or $P_{5\%}$) plane across the $5.5\,$yr boundary (symbols as in Fig.~\ref{fig:ladder}a), showing no obvious temperature--period trend across the two samples. Two of the 28 systems of \citet{Nelemans2026b} have no published $M_1$ and are missing from panel (a).}
\label{fig:wddist}
\end{figure*}

Table~\ref{tab:app_atm} lists the astrometric and atmospheric parameters of all 28 dynamical WDs, and the cool dwarf companions that the photometry excludes (Section~\ref{sec:atm}). Figure~\ref{fig:wddist} compares the masses and temperatures of the primaries with those of \citet{Nelemans2026b}. Figure~\ref{fig:orbit_atlas} shows the remaining $22$ sky orbits, Fig.~\ref{fig:sed_atlas} the SEDs and \gaia{} XP spectra with the best-fitting atmosphere models, and Fig.~\ref{fig:sdss_balmer} presents the parallax-independent SDSS DR18 Balmer line profile fit for WD\,J1042$+$1231.

\begin{table*}
\centering
\caption{Astrometric and atmospheric parameters, photometric limits on cool companions, and eccentricities of all 28 dynamical WDs, in the row order of Table~\ref{tab:dyn}. Atmosphere parameters are evaluated at $d_{\rm orb}$, with $\logg$ from the cooling tracks. The type (Atm) is that of the best-fitting model. Helium-rich fits are listed as DB, since the photometry cannot detect trace hydrogen, or as DC if cooler than $11\,000\,$K, where He\,\textsc{i} lines vanish. For Gaia\,BH27 we adopt the DQ classification of \citet{ElBadry2026_BH27}. Its carbon-dominated atmosphere is not in our grids, so its parameters here are those of the helium-rich fit. WD\,J0012$-$6650, whose DA and helium-rich fits differ by only $\Delta\chi^2 = 4.5$ (Section~\ref{sec:atm_results}), is listed as DA/DC?. ``Excl.\ to'' gives the latest dwarf spectral type that is excluded together with all earlier ones ($\Delta\chi^2 > 9$); L6 is the latest type tested.}
\label{tab:app_atm}
\footnotesize
\setlength{\tabcolsep}{3.4pt}
\begin{tabular}{rllrrrrlrrrrll}
\hline
\# & Designation & \gaia{} DR4 \texttt{source\_id} & \textsc{ruwe} & \texttt{harm} & $N_{\rm tr}$ & $F_{\rm orb}$ & Atm & $\teff$ & $\logg$ & $E(B\!-\!V)$ & $\chi^2_r$ & Excl.\ to & $e$ ($16\text{--}84\%$ or \\
 & & & & & & & & (K) & (cgs) & (mag) & & (SpT) & $5\text{--}95\%$ range) \\
\hline
1 & \textbf{Gaia\,BH27} & \textbf{\texttt{4557629495620225792}} & 6.19 & 0.021 & 114 & 7375 & DQ & 26692 & 9.15 & 0.009 & 6.28 & L2.5 & $0.12\pm0.02$ \\
2 & WD\,J1203$-$0351 & \texttt{3600784101453881088} & 2.44 & 0.072 & 51 & 184 & DA & 6050 & 8.39 & 0.005 & 1.49 & L6 & $0.08_{-0.05}^{+0.11}$ \\
3 & WD\,J1042$+$1231 & \texttt{3884396219531222656} & 1.31 & 0.084 & 48 & 44 & DA & 17363 & 7.80 & 0.018 & 1.32 & L3 & [0.04, 0.89] \\
4 & WD\,J0020$+$3643 & \texttt{378407268981020288} & 1.41 & 0.067 & 102 & 165 & DA & 10564 & 8.70 & 0.021 & 1.01 & L6 & $0.24_{-0.07}^{+0.08}$ \\
5 & WD\,J1622$-$6954 & \texttt{5807319632767564544} & 1.28 & 0.036 & 126 & 114 & DA & 15742 & 7.79 & 0.069 & 1.23 & M8 & [0.01, 0.50] \\
6 & WD\,J1210$+$7102 & \texttt{1684128763493271040} & 2.94 & 0.049 & 82 & 1114 & DC & 8078 & 7.84 & 0.007 & 1.27 & L6 & $0.22\pm0.02$ \\
7 & WD\,J1459$-$1603 & \texttt{6306853535066906752} & 1.27 & 0.011 & 67 & 32 & DC & 10899 & 7.70 & 0.066 & 1.36 & L6 & $0.15_{-0.10}^{+0.16}$ \\
8 & WD\,J2102$-$0545 & \texttt{6910464837232258560} & 1.62 & 0.095 & 66 & 97 & DA & 19546 & 7.70 & 0.026 & 1.44 & M9 & $0.23_{-0.12}^{+0.11}$ \\
9 & WD\,J0621$-$4227 & \texttt{5568621602608540672} & 1.50 & 0.091 & 78 & 120 & DA & 17794 & 7.84 & 0.014 & 1.84 & M6 & [0.01, 0.55] \\
10 & WD\,J0322$-$7037 & \texttt{4643045052124617472} & 1.48 & 0.040 & 76 & 113 & DA & 14094 & 7.86 & 0.026 & 1.23 & L1.5 & [0.13, 0.70] \\
11 & WD\,J2001$-$2903 & \texttt{6750621925595758720} & 1.26 & 0.128 & 59 & 36 & DA & 14114 & 7.75 & 0.064 & 1.34 & L0.5 & [0.02, 0.62] \\
12 & WD\,J0256$-$2200 & \texttt{5079159776572093824} & 2.05 & 0.118 & 75 & 286 & DA & 12750 & 7.84 & 0.013 & 2.41 & L2 & $0.10_{-0.07}^{+0.10}$ \\
13 & WD\,J1213$+$3548 & \texttt{4029401668428466304} & 1.94 & 0.079 & 66 & 44 & DA & 6956 & 7.51 & 0.007 & 1.68 & L6 & $0.45_{-0.16}^{+0.18}$ \\
14 & WD\,J2105$+$1406 & \texttt{1759905696130573312} & 1.50 & 0.045 & 83 & 139 & DA & 13906 & 8.00 & 0.044 & 1.52 & L5.5 & $0.10_{-0.07}^{+0.11}$ \\
15 & WD\,J1152$+$2619 & \texttt{4007148240276435328} & 1.85 & 0.190 & 77 & 106 & DA & 7863 & 7.67 & 0.006 & 0.98 & L6 & $0.21_{-0.14}^{+0.15}$ \\
16 & WD\,J1538$+$7147 & \texttt{1696264593021613568} & 1.29 & 0.020 & 66 & 50 & DA & 14000 & 7.59 & 0.013 & 3.65 & L0 & [0.01, 0.48] \\
17 & WD\,J0945$-$4523 & \texttt{5412355681479151744} & 2.70 & 0.074 & 89 & 259 & DA & 40000 & 7.36 & 0.027 & 4.84 & M6 & [0.01, 0.46] \\
18 & WD\,J0342$+$6205 & \texttt{486639757646213376} & 1.26 & 0.037 & 122 & 66 & DA & 8052 & 7.66 & 0.052 & 1.61 & L1.5 & [0.04, 0.65] \\
19 & WD\,J1705$-$8319 & \texttt{5767904584746674048} & 1.41 & 0.029 & 92 & 99 & DA & 25767 & 8.20 & 0.109 & 1.58 & L3 & [0.01, 0.37] \\
20 & WD\,J2221$-$2327 & \texttt{6626657040444220928} & 2.12 & 0.012 & 77 & 195 & DA & 19797 & 7.78 & 0.013 & 1.72 & L4.5 & $0.09_{-0.07}^{+0.10}$ \\
21 & WD\,J2022$-$2013 & \texttt{6860152422096617472} & 1.31 & 0.063 & 52 & 45 & DA & 7480 & 7.57 & 0.055 & 1.07 & L6 & $0.15_{-0.11}^{+0.15}$ \\
22 & WD\,J0335$-$4621 & \texttt{4834400967742515456} & 2.99 & 0.032 & 76 & 259 & DB & 31964 & 7.59 & 0.007 & 2.47 & L6 & [0.01, 0.53] \\
23 & WD\,J2043$+$0843 & \texttt{1750801056953886848} & 1.26 & 0.178 & 74 & 39 & DC & 4670 & 7.44 & 0.015 & 1.40 & L6 & $0.23_{-0.16}^{+0.20}$ \\
24 & WD\,J0012$-$6650 & \texttt{4707550478748923776} & 1.33 & 0.048 & 88 & 98 & DA/DC? & 8232 & 7.79 & 0.006 & 3.04 & L6 & [0.01, 0.49] \\
25 & WD\,J0126$+$7004 & \texttt{532489804843233536} & 1.35 & 0.032 & 92 & 82 & DA & 6952 & 7.64 & 0.011 & 1.17 & L5 & [0.01, 0.33] \\
26 & WD\,J0026$-$2634 & \texttt{2322682682628766336} & 1.34 & 0.084 & 65 & 76 & DA & 6652 & 7.62 & 0.007 & 1.27 & L6 & [0.02, 0.60] \\
27 & WD\,J0440$-$3245 & \texttt{4871396815301544576} & 1.26 & 0.214 & 95 & 55 & DC & 8375 & 7.63 & 0.008 & 2.45 & L6 & [0.01, 0.48] \\
28 & WD\,J2132$-$0943 & \texttt{6894065174627576704} & 1.25 & 0.110 & 62 & 36 & DA & 8857 & 7.54 & 0.012 & 1.36 & L5 & [0.04, 0.88] \\
\hline
\end{tabular}
\end{table*}

\section{Sensitivity of the companion masses to priors and systematics}
\label{app:priors}

Table~\ref{tab:sens} shows how the companion mass of each system responds when a single ingredient of the analysis is changed at a time. The first three alternatives replace one of the priors: flat in $\aast$ instead of log-uniform in $M_2$, half-normal in $e$ (width $0.45$, truncated at $e < 0.8$) instead of uniform, and an upper period bound of $35\,$yr instead of $100\,$yr. The next three change the treatment of the data: omitting ZTF, omitting the refraction correction (Section~\ref{sec:mcmc}), and a Student-$t$ likelihood ($\nu = 4$) for the \gaia{} transits of the four high-jitter systems. The Gaussian Thiele--Innes columns adopt a zero-mean Gaussian prior on $(A, B, F, G)$ of width $2.5\,\max(\varpi, 1)\,(\porb/\mathrm{yr})^{2/3}\,$mas (and at least $1\,$mas), and show how strongly this apparently innocuous choice acts on open arcs.

\begin{table*}
\centering
\caption{Sensitivity of $M_2$ (in $\msun$) to priors and systematics, in the row order of Table~\ref{tab:dyn}. Values are posterior medians for closed orbits and $5\,$per cent lower limits for open arcs, except for the two \gaia{}-only columns, which are always $5\,$per cent lower limits. TI denotes a Gaussian prior on the Thiele--Innes elements. The last two columns give the posterior probability of $M_2 > 1.37\msun$ in the baseline fit (the prior alone gives $0.47$) and the $\Delta\chi^2$ between the best fit with $M_2 \leq 1.37\msun$ and the best fit overall. Uncorr.\ omits the refraction correction of the archival positions. In the No ZTF and Uncorr.\ columns a lower limit marks an orbit that closes only with ZTF or with the correction. Dashes mark tests that do not apply, either for lack of archival data or because the system has low jitter.}
\label{tab:sens}
\footnotesize
\setlength{\tabcolsep}{1.4pt}
\begin{tabular}{rllrrrrrrrrrrrrr}
\hline
\# & Designation & Orbit & $P_{95\%}/P_{5\%}$ & Baseline & Flat $\aast$ & Half-normal $e$ & $P < 35\,$yr & No ZTF & Uncorr. & Student-$t$ & TI & \gaia{}-only & \gaia{}-only TI & $p_{>1.37}$ & $\Delta\chi^2$ \\
\hline
1 & Gaia\,BH27 & closed & 1.17 & 8.14 & 8.17 & 8.14 & 8.14 & 8.28 & 8.14 & --- & 8.33 & $>3.93$ & $>5.40$ & 1.00 & 320.5 \\
2 & WD\,J1203$-$0351 & closed & 1.73 & 1.35 & 1.36 & 1.34 & 1.34 & $>1.10$ & 1.33 & 1.38 & 1.47 & $>0.80$ & $>4.89$ & 0.46 & 0.0 \\
3 & WD\,J1042$+$1231 & open & 3.60 & $>0.96$ & $>1.07$ & $>0.88$ & $>0.94$ & $>0.68$ & $>1.13$ & --- & $>2.09$ & $>0.67$ & $>5.31$ & 0.85 & 1.7 \\
4 & WD\,J0020$+$3643 & closed & 1.47 & 1.13 & 1.15 & 1.13 & 1.13 & 1.18 & 1.13 & --- & 1.30 & $>0.67$ & $>0.88$ & 0.18 & 0.0 \\
5 & WD\,J1622$-$6954 & open & 4.96 & $>0.68$ & $>0.75$ & $>0.68$ & $>0.67$ & --- & --- & --- & $>2.04$ & $>0.68$ & $>2.04$ & 0.64 & 0.0 \\
6 & WD\,J1210$+$7102 & closed & 1.22 & 0.63 & 0.64 & 0.63 & 0.63 & 0.64 & 0.65 & --- & 0.64 & $>0.66$ & $>0.88$ & 0.00 & 0.0 \\
7 & WD\,J1459$-$1603 & closed & 1.59 & 0.55 & 0.57 & 0.54 & 0.55 & 0.57 & 0.50 & 0.58 & 0.72 & $>0.21$ & $>2.87$ & 0.02 & 0.0 \\
8 & WD\,J2102$-$0545 & closed & 1.45 & 0.55 & 0.55 & 0.55 & 0.55 & 0.55 & $>0.47$ & --- & 0.55 & $>0.48$ & $>0.49$ & 0.00 & 0.0 \\
9 & WD\,J0621$-$4227 & open & 4.36 & $>0.53$ & $>0.54$ & $>0.53$ & $>0.53$ & --- & --- & --- & $>0.60$ & $>0.53$ & $>0.60$ & 0.16 & 0.0 \\
10 & WD\,J0322$-$7037 & open & 6.50 & $>0.52$ & $>0.53$ & $>0.51$ & $>0.52$ & --- & --- & --- & $>0.71$ & $>0.52$ & $>0.71$ & 0.21 & 0.0 \\
11 & WD\,J2001$-$2903 & open & 5.78 & $>0.49$ & $>0.62$ & $>0.48$ & $>0.43$ & $>0.48$ & $>0.54$ & --- & $>3.62$ & $>0.39$ & $>4.61$ & 0.67 & 0.0 \\
12 & WD\,J0256$-$2200 & closed & 1.47 & 0.50 & 0.51 & 0.50 & 0.50 & $>0.44$ & 0.52 & --- & 0.53 & $>0.47$ & $>0.66$ & 0.00 & 0.0 \\
13 & WD\,J1213$+$3548 & closed & 1.33 & 0.42 & 0.45 & 0.38 & 0.42 & 0.51 & 0.42 & 0.21 & 0.88 & $>0.11$ & $>3.00$ & 0.03 & 0.0 \\
14 & WD\,J2105$+$1406 & closed & 1.78 & 0.53 & 0.53 & 0.52 & 0.52 & $>0.41$ & 0.53 & --- & 0.58 & $>0.44$ & $>0.82$ & 0.00 & 0.0 \\
15 & WD\,J1152$+$2619 & closed & 1.49 & 0.36 & 0.38 & 0.36 & 0.36 & $>0.31$ & 0.37 & 0.35 & 0.52 & $>0.23$ & $>4.21$ & 0.00 & 0.0 \\
16 & WD\,J1538$+$7147 & open & 3.43 & $>0.32$ & $>0.33$ & $>0.32$ & $>0.32$ & $>0.33$ & $>0.34$ & --- & $>0.53$ & $>0.30$ & $>4.04$ & 0.06 & 0.0 \\
17 & WD\,J0945$-$4523 & open & 4.08 & $>0.27$ & $>0.27$ & $>0.27$ & $>0.27$ & --- & --- & --- & $>0.99$ & $>0.27$ & $>0.99$ & 0.06 & 0.0 \\
18 & WD\,J0342$+$6205 & open & 5.39 & $>0.24$ & $>0.27$ & $>0.24$ & $>0.24$ & $>0.22$ & $>0.25$ & --- & $>2.19$ & $>0.29$ & $>3.45$ & 0.30 & 1.1 \\
19 & WD\,J1705$-$8319 & open & 4.15 & $>0.32$ & $>0.33$ & $>0.32$ & $>0.32$ & --- & --- & --- & $>1.32$ & $>0.32$ & $>1.32$ & 0.15 & 0.0 \\
20 & WD\,J2221$-$2327 & closed & 1.45 & 0.24 & 0.24 & 0.24 & 0.24 & 0.24 & 0.23 & --- & 0.28 & $>0.20$ & $>0.46$ & 0.00 & 0.0 \\
21 & WD\,J2022$-$2013 & closed & 1.68 & 0.20 & 0.22 & 0.20 & 0.20 & $>0.13$ & $>0.15$ & --- & 0.37 & $>0.12$ & $>2.04$ & 0.00 & 0.0 \\
22 & WD\,J0335$-$4621 & open & 5.39 & $>0.19$ & $>0.20$ & $>0.19$ & $>0.19$ & --- & --- & --- & $>0.51$ & $>0.19$ & $>0.51$ & 0.06 & 0.0 \\
23 & WD\,J2043$+$0843 & closed & 1.95 & 0.15 & 0.16 & 0.15 & 0.15 & $>0.11$ & 0.15 & --- & 0.19 & $>0.11$ & $>3.09$ & 0.00 & 0.1 \\
24 & WD\,J0012$-$6650 & open & 5.49 & $>0.17$ & $>0.19$ & $>0.17$ & $>0.17$ & --- & --- & --- & $>1.25$ & $>0.17$ & $>1.25$ & 0.14 & 0.0 \\
25 & WD\,J0126$+$7004 & open & 2.18 & $>0.12$ & $>0.13$ & $>0.12$ & $>0.12$ & $>0.12$ & $>0.12$ & --- & $>0.18$ & $>0.11$ & $>2.57$ & 0.00 & 0.0 \\
26 & WD\,J0026$-$2634 & open & 3.87 & $>0.10$ & $>0.10$ & $>0.10$ & $>0.10$ & $>0.10$ & $>0.10$ & --- & $>0.11$ & $>0.10$ & $>2.58$ & 0.00 & 0.0 \\
27 & WD\,J0440$-$3245 & open & 5.91 & $>0.07$ & $>0.08$ & $>0.07$ & $>0.07$ & --- & --- & --- & $>3.12$ & $>0.07$ & $>3.12$ & 0.18 & 0.0 \\
28 & WD\,J2132$-$0943 & open & 4.35 & $>0.06$ & $>0.06$ & $>0.06$ & $>0.06$ & $>0.06$ & $>0.06$ & --- & $>0.07$ & $>0.07$ & $>2.75$ & 0.00 & 0.0 \\
\hline
\end{tabular}
\end{table*}

\section{Double white dwarfs with two luminous components}
\label{app:twowd}

\begin{figure*}
\centering
\includegraphics[width=0.90\textwidth]{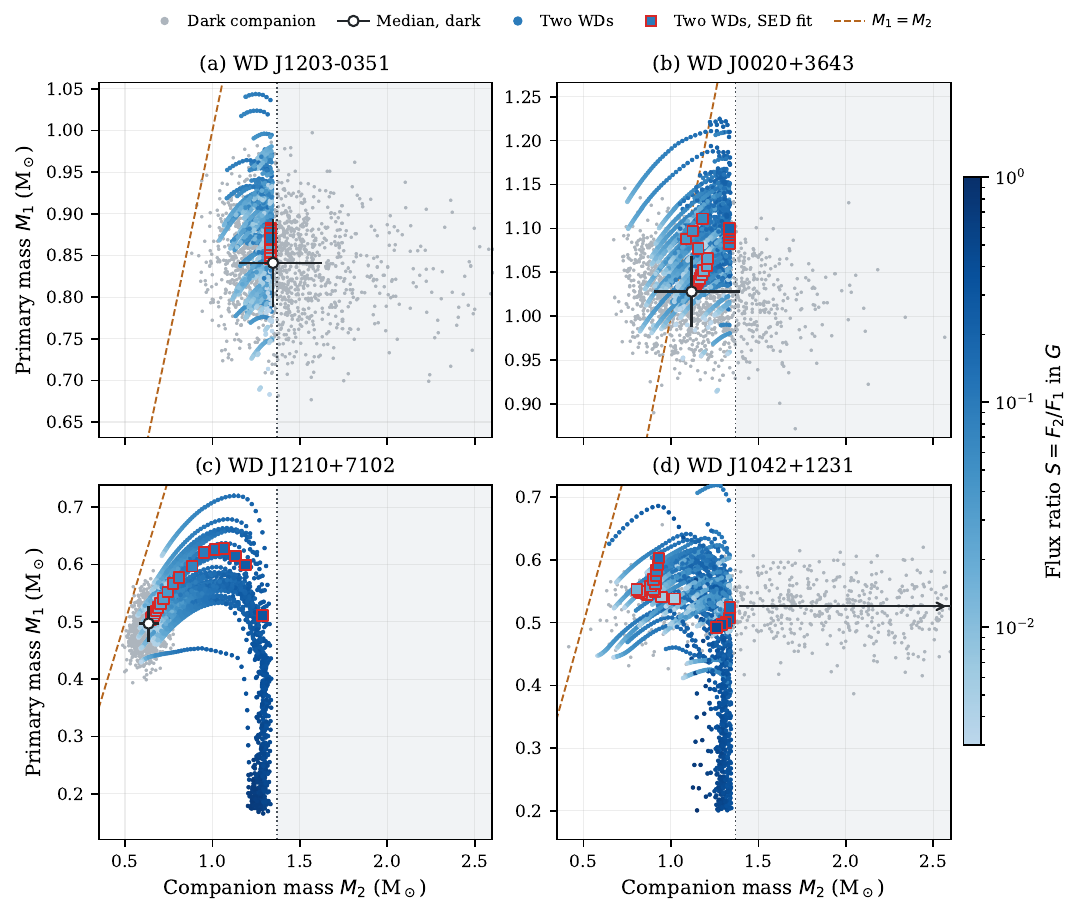}
\script{figA8_double_wd_500pc.py}
\caption{Primary and companion masses that reproduce the data of four systems, following Fig.~5 of \citet{Nelemans2026a}. Grey points are posterior draws for a dark companion, with the median and $68\,$per cent intervals in black (an arrow where the median lies outside the panel). Blue points are pairs of WDs that reproduce the observed $\aast$, $G$-band flux, and $\teff$, coloured by the flux ratio $S$. Each trail follows one posterior draw, and moves to larger $M_2$ as the companion becomes brighter. Red squares show pairs that also fit the XP spectrum and photometry ($\Delta\chi^2 < 4$ with respect to a single WD). Masses above $1.37\msun$ (shaded) are too large for a WD. WD\,J1203$-$0351 and WD\,J1042$+$1231 are in class B, WD\,J0020$+$3643 and WD\,J1210$+$7102 in class C.}
\label{fig:twowd}
\end{figure*}

To find pairs of WDs that reproduce the observations (Section~\ref{sec:classes}), we require for a given flux ratio $S \leq 1$ that the two $G$-band fluxes add up to that of the single-WD fit, that $(T_1 + S\,T_2)/(1 + S)$ equals its $\teff$, and that equation~(\ref{eq:a2_light}) returns the observed $\mathcal{A}_2$. With the cooling tracks of Section~\ref{sec:atm} (\citealt{Bedard2020} above $0.45\msun$, and \citealt{Istrate2016} and \citealt{Althaus2013} below), these conditions fix $M_1$, $M_2$, $T_1$, and $T_2$. We solve them for $2000$ posterior draws per system, for WDs with the composition of the primary, masses of $0.15\text{--}1.37\msun$, temperatures of $2000\text{--}60\,000\,$K, and cooling ages below $10\,$Gyr. At the median $\aast$ and $M_1$, 23 of the 28 systems have a solution with two WDs (Table~\ref{tab:twowd}). The exceptions are Gaia\,BH27 and the four class B systems, and WD\,J1203$-$0351 only just fails. For four systems we also fitted the XP spectrum and photometry with two WDs (Fig.~\ref{fig:twowd}). Without the astrometry, every flux ratio up to $S = 1$ is acceptable in all four.

\begin{table*}
\centering
\caption{Component masses as a function of the flux ratio $S = F_2/F_1$ in $G$, in the row order of Table~\ref{tab:dyn}. We list posterior medians for photocentres on the primary's side of the barycentre, and the probability that $M_2 < 1.37\msun$. Where no WD can supply the required mass and flux, we assume equal temperatures for both components. For open arcs, the medians depend on the prior. The last column gives the flux ratios for which at least $5\,$per cent of the posterior draws have a solution with two WDs.}
\label{tab:twowd}
\footnotesize
\setlength{\tabcolsep}{6.0pt}
\begin{tabular}{rlcrrrrrrrrrrrrr}
\hline
 & & & \multicolumn{2}{c}{$S = 0$ (dark)} & \multicolumn{2}{c}{$S = 0.05$} & \multicolumn{2}{c}{$S = 0.1$} & \multicolumn{2}{c}{$S = 0.2$} & \multicolumn{4}{c}{$p(M_2 < 1.37\msun)$ at $S =$} & Two WDs \\
\# & Designation & Class & $M_1$ & $M_2$ & $M_1$ & $M_2$ & $M_1$ & $M_2$ & $M_1$ & $M_2$ & $0$ & $0.05$ & $0.1$ & $0.2$ & for $S$ \\
\hline
1 & Gaia\,BH27 & A & 1.25 & 8.12 & 1.26 & 9.26 & 1.26 & 10.5 & 1.28 & 13.4 & 0.00 & 0.00 & 0.00 & 0.00 & none \\
2 & WD\,J1203$-$0351 & B & 0.84 & 1.35 & 0.86 & 1.55 & 0.88 & 1.77 & 0.92 & 2.25 & 0.54 & 0.21 & 0.03 & 0.00 & $<0.073$ \\
3 & WD\,J1042$+$1231 & B & 0.53 & 2.99 & 0.54 & 3.49 & 0.56 & 3.98 & 0.58 & 5.08 & 0.15 & 0.10 & 0.07 & 0.03 & $<0.14$ \\
4 & WD\,J0020$+$3643 & C & 1.03 & 1.12 & 1.05 & 1.31 & 1.06 & 1.48 & 1.08 & 1.88 & 0.82 & 0.60 & 0.34 & 0.03 & $<0.16$ \\
5 & WD\,J1622$-$6954 & B & 0.52 & 1.76 & 0.54 & 2.03 & 0.55 & 2.31 & 0.57 & 2.94 & 0.36 & 0.27 & 0.20 & 0.10 & $<0.49$ \\
6 & WD\,J1210$+$7102 & C & 0.50 & 0.64 & 0.54 & 0.76 & 0.57 & 0.88 & 0.57 & 1.11 & 1.00 & 1.00 & 1.00 & 1.00 & $<0.63$ \\
7 & WD\,J1459$-$1603 & C & 0.45 & 0.55 & 0.49 & 0.64 & 0.52 & 0.74 & 0.53 & 0.95 & 0.98 & 0.97 & 0.96 & 0.89 & $<0.88$ \\
8 & WD\,J2102$-$0545 & C & 0.49 & 0.55 & 0.52 & 0.65 & 0.55 & 0.76 & 0.57 & 0.97 & 1.00 & 1.00 & 1.00 & 1.00 & $<0.72$ \\
9 & WD\,J0621$-$4227 & C & 0.55 & 0.72 & 0.57 & 0.86 & 0.59 & 0.99 & 0.61 & 1.23 & 0.84 & 0.79 & 0.74 & 0.58 & $<0.68$ \\
10 & WD\,J0322$-$7037 & C & 0.54 & 0.84 & 0.57 & 1.00 & 0.59 & 1.15 & 0.60 & 1.34 & 0.79 & 0.72 & 0.65 & 0.45 & $<0.68$ \\
11 & WD\,J2001$-$2903 & B & 0.49 & 2.28 & 0.51 & 2.66 & 0.53 & 3.04 & 0.55 & 3.88 & 0.33 & 0.31 & 0.27 & 0.18 & $<0.68$ \\
12 & WD\,J0256$-$2200 & C & 0.53 & 0.50 & 0.56 & 0.60 & 0.59 & 0.70 & 0.63 & 0.92 & 1.00 & 1.00 & 1.00 & 1.00 & $<0.82$ \\
13 & WD\,J1213$+$3548 & C & 0.38 & 0.42 & 0.42 & 0.51 & 0.44 & 0.59 & 0.45 & 0.77 & 0.97 & 0.97 & 0.96 & 0.91 & $\leq 1$ \\
14 & WD\,J2105$+$1406 & C & 0.61 & 0.52 & 0.66 & 0.63 & 0.70 & 0.74 & 0.74 & 0.98 & 1.00 & 1.00 & 1.00 & 0.98 & $<0.94$ \\
15 & WD\,J1152$+$2619 & C & 0.45 & 0.36 & 0.48 & 0.45 & 0.52 & 0.53 & 0.55 & 0.70 & 1.00 & 1.00 & 1.00 & 0.99 & $\leq 1$ \\
16 & WD\,J1538$+$7147 & C & 0.43 & 0.52 & 0.44 & 0.61 & 0.45 & 0.71 & 0.47 & 0.91 & 0.94 & 0.93 & 0.90 & 0.81 & $<0.88$ \\
17 & WD\,J0945$-$4523 & C & 0.45 & 0.41 & 0.45 & 0.48 & 0.45 & 0.56 & 0.45 & 0.71 & 0.94 & 0.92 & 0.91 & 0.88 & $<0.56$ \\
18 & WD\,J0342$+$6205 & C & 0.44 & 0.61 & 0.46 & 0.74 & 0.48 & 0.86 & 0.52 & 1.07 & 0.70 & 0.68 & 0.65 & 0.59 & $\leq 1$ \\
19 & WD\,J1705$-$8319 & C & 0.76 & 0.47 & 0.80 & 0.59 & 0.84 & 0.70 & 0.89 & 0.94 & 0.85 & 0.83 & 0.80 & 0.74 & $\leq 1$ \\
20 & WD\,J2221$-$2327 & C & 0.52 & 0.24 & 0.56 & 0.30 & 0.59 & 0.37 & 0.65 & 0.52 & 1.00 & 1.00 & 1.00 & 1.00 & $\leq 1$ \\
21 & WD\,J2022$-$2013 & C & 0.40 & 0.20 & 0.44 & 0.26 & 0.46 & 0.31 & 0.51 & 0.43 & 1.00 & 1.00 & 1.00 & 1.00 & $0.008\text{--}1$ \\
22 & WD\,J0335$-$4621 & C & 0.45 & 0.31 & 0.49 & 0.38 & 0.52 & 0.45 & 0.54 & 0.59 & 0.94 & 0.93 & 0.92 & 0.89 & $\leq 1$ \\
23 & WD\,J2043$+$0843 & C & 0.33 & 0.15 & 0.37 & 0.20 & 0.42 & 0.25 & 0.45 & 0.35 & 1.00 & 1.00 & 1.00 & 1.00 & $0.02\text{--}1$ \\
24 & WD\,J0012$-$6650 & C & 0.49 & 0.37 & 0.54 & 0.45 & 0.57 & 0.54 & 0.62 & 0.72 & 0.86 & 0.84 & 0.82 & 0.78 & $\leq 1$ \\
25 & WD\,J0126$+$7004 & C & 0.43 & 0.18 & 0.46 & 0.23 & 0.50 & 0.29 & 0.55 & 0.41 & 1.00 & 1.00 & 1.00 & 1.00 & $0.01\text{--}1$ \\
26 & WD\,J0026$-$2634 & C & 0.42 & 0.12 & 0.44 & 0.16 & 0.49 & 0.21 & 0.55 & 0.32 & 1.00 & 1.00 & 1.00 & 1.00 & $0.02\text{--}1$ \\
27 & WD\,J0440$-$3245 & C & 0.43 & 0.18 & 0.44 & 0.23 & 0.45 & 0.28 & 0.51 & 0.40 & 0.82 & 0.81 & 0.80 & 0.77 & $\leq 1$ \\
28 & WD\,J2132$-$0943 & C & 0.40 & 0.08 & 0.42 & 0.11 & 0.44 & 0.14 & 0.53 & 0.24 & 1.00 & 1.00 & 1.00 & 1.00 & $0.04\text{--}1$ \\
\hline
\end{tabular}
\end{table*}

\raggedbottom
\section{Faint sources towards the Galactic bulge}
\label{app:rejects}

Table~\ref{tab:rejects} lists the 15 isolated point sources that fail the single-WD cut (step~6 of Table~\ref{tab:cuts}), together with four sources of the same kind that pass it. All 19 lie within $17^\circ$ of the Galactic centre, are fainter than $G = 19.7$ and have an astrometric excess noise of $2.7$--$40\,$mas, whereas only one of the other 44 WDs of the sample lies in this direction. Their blackbody fits are cooler than $4000\,$K or larger than $0.030\rsun$ at the parallax distance, and one source would lie $4\,$pc from the Sun. We consider their parallaxes unreliable, most likely because of crowding, and the sources themselves to be more distant cool stars. The four sources that pass step~6 have $F_{\rm orb}$ between 12 and 21 and fail step~7: two have a blend model that rivals the orbit and two have best periods of less than a month. They are among the 20 WDs rejected at step 7 (Section~\ref{sec:nondyn}).

\begin{table*}
\centering
\caption{Isolated point sources towards the Galactic bulge. We list the \gaia{} DR4 \texttt{source\_id}, Galactic coordinates, $G$, $G_{\rm BP}-G_{\rm RP}$, the distance from the parallax, the astrometric excess noise (AEN), the blackbody temperature and radius, and the step at which the source is rejected. At step~6, $T$ and $R$ mark $\teff \le 4000\,$K and $R \ge 0.030\rsun$; at step~7, a blend model that rivals the orbit or a best period of less than a month.}
\label{tab:rejects}
\footnotesize
\setlength{\tabcolsep}{8.0pt}
\begin{tabular}{lrrrrrrrrl}
\hline
\gaia{} DR4 ID & $l$ & $b$ & $G$ & BP$-$RP & $d$ & AEN & $T_{\rm bb}$ & $R_{\rm bb}$ & Step \\
 & (deg) & (deg) & (mag) & (mag) & (pc) & (mas) & (K) & ($\rsun$) & \\
\hline
4039715676102052352 & $-1.1$ & $-6.7$ & 20.36 & 0.53 & 4 & 40.1 & 2736 & 0.003 & 6: $T$ \\
4040888751751177600 & $-6.7$ & $-3.5$ & 20.23 & 1.67 & 110 & 4.4 & 3902 & 0.020 & 6: $T$ \\
4068153857119448832 & $+4.1$ & $+2.5$ & 20.30 & 2.39 & 61 & 4.9 & 3057 & 0.025 & 6: $T$ \\
4068281606544894208 & $+3.2$ & $+3.5$ & 20.14 & 1.55 & 110 & 4.0 & 3287 & 0.038 & 6: $T$, $R$ \\
4093371843358925312 & $+14.6$ & $-5.0$ & 20.36 & 1.65 & 133 & 3.9 & 3750 & 0.028 & 6: $T$ \\
4109115578551361024 & $-1.2$ & $+6.4$ & 20.39 & 1.84 & 140 & 4.2 & 3502 & 0.036 & 6: $T$, $R$ \\
4109842557673086848 & $-0.4$ & $+5.6$ & 20.47 & 1.98 & 73 & 4.7 & 3283 & 0.021 & 6: $T$ \\
4117980111900501120 & $+5.0$ & $+5.3$ & 20.14 & 1.66 & 172 & 3.3 & 3595 & 0.044 & 6: $T$, $R$ \\
4124506297498078720 & $+8.2$ & $+9.3$ & 19.84 & 1.15 & 266 & 2.7 & 4902 & 0.036 & 6: $R$ \\
4137141232289772800 & $+9.7$ & $+10.0$ & 19.89 & 1.36 & 227 & 3.3 & 3979 & 0.053 & 6: $T$, $R$ \\
5959987204606410880 & $-12.4$ & $-3.6$ & 20.44 & 1.85 & 100 & 3.8 & 3652 & 0.020 & 6: $T$ \\
6028279761574816000 & $-7.1$ & $+5.7$ & 20.07 & 1.58 & 125 & 5.6 & 3981 & 0.025 & 6: $T$ \\
6028811925183968512 & $-4.9$ & $+5.1$ & 20.23 & 1.81 & 143 & 3.8 & 3539 & 0.036 & 6: $T$, $R$ \\
6736798629213128320 & $+3.1$ & $-11.8$ & 19.99 & 1.31 & 233 & 3.5 & 4322 & 0.041 & 6: $R$ \\
6737122538442966144 & $+3.1$ & $-11.9$ & 19.74 & 1.03 & 273 & 2.7 & 4895 & 0.039 & 6: $R$ \\
4039236666847633408 & $-3.0$ & $-7.6$ & 20.42 & 1.08 & 111 & 3.9 & 5038 & 0.010 & 7: blend \\
4042547188982748544 & $-2.3$ & $-6.3$ & 20.05 & 1.22 & 96 & 4.1 & 4718 & 0.012 & 7: blend \\
4090269532693747584 & $+11.1$ & $-5.0$ & 20.26 & 1.32 & 144 & 3.3 & 4409 & 0.020 & 7: short $P$ \\
4098639569264754688 & $+15.6$ & $-6.2$ & 20.39 & 1.16 & 107 & 5.6 & 4453 & 0.014 & 7: short $P$ \\
\hline
\end{tabular}
\end{table*}

\section{Archival astrometry, photometry and model atmospheres}
\label{app:archival}

This appendix records the survey-specific reduction recipes used for the archival astrometry (Section~\ref{sec:mcmc}), and the photometric conversions and model atmospheres used for the SED fits (Section~\ref{sec:atm}).

\begin{itemize}
\item \textit{SDSS DR16 ($1999\text{--}2008$):} Single-epoch catalogue positions as published \citep{Ahumada2020_SDSS16}, calibrated in the $r$ band without a local DR4 frame tie, with $40\,$mas per coordinate. This is close to the rms that \citet{Pier2003} found for point sources of this brightness, where refraction and the reference catalogue rather than photon noise set the error.
\item \textit{Pan-STARRS1 DR2 ($2009\text{--}2015$):} Individual $i$-, $z$-, and $y$-band detections \citep{Chambers2016_PS1}. We subtract their median offset from quiet \gaia{} DR4 reference stars within $3\,$arcmin, whose single-star solution fits well ($\textsc{ruwe} < 1.15$; $15 < G < 19.2$), propagated to the PS1 epoch. This removes field-dependent zero-point shifts of a few mas. We keep detections within $0.45\,$arcsec of the position that the DR4 position and proper motion of the WD predict, clip each annual bin at $3.5$ times the scaled median absolute deviation (with the threshold kept between $52$ and $90\,$mas), and add a $12\,$mas floor in quadrature. The statistical error of a bin is the larger of its formal error and its scatter divided by $\sqrt{n}$. Because a bin of two to four detections can look precise by chance, this scatter is never taken below that of all detections of the star about their annual means (typically $30\,$mas).
\item \textit{ZTF DR24 ($2020\text{--}2026$):} Single-exposure PSF catalogues \citep{Masci2019_ZTF} in the $r$ and $i$ bands, up to four of the best frames per year. A linear plate model, fitted to $\sim 10^2\text{--}10^3$ quiet reference stars in a box of half-width $0.22^\circ$, ties each exposure to the DR4 frame at its own epoch and removes zero-point shifts, rotation and scale errors. We reject centroids more than $110\,$mas from the median. An annual median of $N$ exposures has an uncertainty $\max(\sigma_{\rm cat}, \sigma_{\rm phot})/\sqrt{N}$, where $\sigma_{\rm cat}$ is the median plate-fit residual (MAD) and $\sigma_{\rm phot} = 25\times 10^{0.20\max(G-18,0)}\,$mas, combined in quadrature with an $18\,$mas floor (and a further $22\,$mas for single-exposure bins). The term $\sigma_{\rm phot}$, which grows with magnitude as for a centroid limited by photon noise, is a deliberately conservative error for one exposure.
\end{itemize}

For the multi-band SED fits (Section~\ref{sec:atm}), the UV and optical surveys are on the AB system as published. We convert the Vega magnitudes of APASS and 2MASS \citep{BlantonRoweis2007}, VISTA VHS \citep{GonzalezFernandez2018}, and WISE \citep{Jarrett2011} to AB using their published offsets, and adopt minimum photometric errors of $0.04\,$mag in the optical and infrared and $0.08\,$mag in GALEX.

\textit{Model atmospheres.} The model spectra are described in Section~\ref{sec:atm}. For hydrogen-rich (DA) atmospheres, we use the pure-hydrogen grid with H$_2$ molecular lines ($5000\text{--}40\,000\,$K, $7 \leq \logg \leq 9$). It is based on the $\langle$3D$\rangle$ models of \citet{Tremblay2013,Tremblay2015} with hydrogen line profiles from \citet{Tremblay2009}, extended with 1D models outside the domain covered by the 3D convection models. For helium-rich atmospheres, we use the DB/DBA/DC grids ($4500\text{--}40\,000\,$K, $7 \leq \logg \leq 9$, pure He and $\log(\mathrm{H/He}) = -5$), based on \citet{Cukanovaite2021} and similarly extended with 1D models. Outside the $\logg$ range of the grids we hold the model spectrum at the nearest edge, whereas $\teff$ is bounded by the edges of the grids. We compute synthetic broad-band fluxes as the unweighted mean of the model spectrum within $\pm 4.5\,$per cent of each band's effective wavelength, rather than by integrating over the full filter curves. This is adequate in the optical and near-infrared, but approximate in the GALEX NUV band for cool WDs.

\bsp
\end{document}